\documentclass[twocolumn,preprintnumbers,superscriptaddress,noshowpacs]{revtex4-2}

\usepackage{graphicx}
\usepackage{dcolumn}
\usepackage{bm}
\usepackage{amsmath}
\usepackage{amssymb}
\usepackage{gensymb}
\usepackage[T2A]{fontenc}
\usepackage{multirow}
\usepackage{xcolor}
\usepackage{float}
\usepackage{changes}
\usepackage{url}
\usepackage{hyperref}
\allowdisplaybreaks

\def\arcsec{\hbox{$^{\prime\prime}$}}

\def\farcm{\hbox{$\,.\mkern-4mu^\prime$}}
\def\farcs{\hbox{$\,.\!\!^{\prime\prime}$}}
\def\kms{km\,s$^{-1}${}}
\def\flunit{erg\,s$^{-1}$\,cm$^{-2}$\,\AA$^{-1}${}}
\newcommand{\aap}{Astronomy and Astrophysics}
\newcommand{\pasp}{Publications of the ASP}
\newcommand{\aj}{Astronomical Journal}
\newcommand{\apjs}{Astrophysical Journal, Supplement}
\newcommand{\mnras}{Monthly Notices of the RAS}

\renewcommand{\AA}{\ensuremath{\mathring{A}}}

\begin{document}
\title{Data Reduction for the TDS Spectrograph at CMO SAI MSU}
\author{\firstname{A.~V.}~\surname{Dodin}}
\email{dodin_nv@mail.ru}
\affiliation{Sternberg Astronomical Institute, M.V.~Lomonosov Moscow State University, Universitetskii pr. 13, Moscow, 119234, Russia\\}

\author{\firstname{S.~A.}~\surname{Potanin}}
\affiliation{Sternberg Astronomical Institute, M.V.~Lomonosov Moscow State University, Universitetskii pr. 13, Moscow, 119234, Russia\\}

\author{\firstname{V.~A.}~\surname{Pimkina}}
\affiliation{Sternberg Astronomical Institute, M.V.~Lomonosov Moscow State University, Universitetskii pr. 13, Moscow, 119234, Russia\\}
\affiliation{Faculty of Physics, M.V.~Lomonosov Moscow State University, Leninskie Gory 1, Moscow, 119991, Russia\\}

\author{\firstname{K.~A.}~\surname{Lyzenko}}
\affiliation{Sternberg Astronomical Institute, M.V.~Lomonosov Moscow State University, Universitetskii pr. 13, Moscow, 119234, Russia\\}
\affiliation{Faculty of Physics, M.V.~Lomonosov Moscow State University, Leninskie Gory 1, Moscow, 119991, Russia\\}

\author{\firstname{V.~Yu.}~\surname{Lander}}
\affiliation{Sternberg Astronomical Institute, M.V.~Lomonosov Moscow State University, Universitetskii pr. 13, Moscow, 119234, Russia\\}

\author{\firstname{N.~I.}~\surname{Shatsky}}
\affiliation{Sternberg Astronomical Institute, M.V.~Lomonosov Moscow State University, Universitetskii pr. 13, Moscow, 119234, Russia\\}

\date{\today}

\begin{abstract}
We summarize seven years of experience in observations and data reduction with the Transient Double-beam Spectrograph (TDS) on the 2.5-m telescope of the Caucasian Mountain Observatory (CMO) of SAI MSU. We describe the capabilities, limitations and specific features of TDS observations of point-like sources. We present an original implementation of optimal extraction and a method of telluric correction based on synthetic spectra of standard stars. As of 2026, we have selected 174 standard stars of spectral type A0V, for 156 stars model spectra reproduce the observed spectral lines to an accuracy of $\lesssim1\%;$ of these, 77 can be used for spectrophotometric calibration to an accuracy of $\sim2\%$, alongside stars from other spectrophotometric lists. We examine the accuracy of the flux calibration for different slit widths and discuss best practices for measuring radial velocities and equivalent widths from low-resolution spectra.

\end{abstract}

\maketitle

\section{Introduction}
 \label{sect:introduct}
The Transient Double-beam Spectrograph (TDS) was commissioned in 2020; the instrument is described in \citet{Potanin-2020}. Spectra can be recorded simultaneously in two channels, B ($3550-5790$\AA) (or G $4310-5440$\AA) and R ($5700-7500$\AA), with the light split between them by a dichroic mirror. A set of three slits is available, with a length of $\approx3^\prime$ and widths of $1\arcsec,$ $1\farcs5$ and $10\arcsec,$ as well as an open aperture $\approx3^\prime$ in diameter for target acquisition and slitless spectroscopy. The target is kept on the slit by the telescope's facility off-axis autoguider, using a bright star close to the target.

The TDS is permanently mounted at the Cassegrain focus of the 2.5-m telescope of the Caucasian Mountain Observatory (CMO) of SAI MSU, which allows it to be used sequentially with other instruments (a high-resolution spectrograph, a visible-range camera, a camera and spectrograph for the IR range $1.0-2.5$\,$\mu$m, a mid-IR photometer for $3-5$\,$\mu$m and a speckle polarimeter \footnote{\url{https://obs.sai.msu.ru/cmo/sai25/}}).

Since the TDS was commissioned, we have gained experience in obtaining and reducing TDS data. There is therefore now a need to add specifics to the general description of the data reduction presented in the first paper \citep{Potanin-2020}, and to give recommendations for various spectroscopic tasks: radial velocity measurements (e.g. \citep{2024A&A...683L..17S} and references therein), spectrophotometry \citep{2024A&A...684L..25D, 2026SoSyR..60...10B}, spectroscopy of faint objects \citep{2020AstL...46..429D,2021MNRAS.508.3820S,2021AstL...47..661D,2022AstL...48..767K,2023AstBu..78..283B,2023AstL...49..599Z,2024AstL...50..744K}, and studies of rapid variability in line profiles and equivalent widths \citep{2025ATsir1660....1K}. The aim of this paper is to describe the capabilities, limitations and specific features of the instrument, and to provide the most up-to-date and complete description of the reduction methods used. Most observations made with the TDS are of point sources, so the problems of reducing spectra of extended sources may not be covered in full, owing to our limited experience with such data. For the same reason, some characteristics of the G channel are not given.


\section{Frame calibration}
\subsection{Dark current}
Correcting for the dark signal and its associated noise is critical when reducing data on faint objects. For the TDS, two problems matter most for the quality of the reduction: persistence (an enhanced dark signal in pixels that received a strong signal in previous exposures) and hot pixels.

\subsubsection{Constructing the dark frame}
To construct a dark frame, we average $N$ (usually $N=10-12$) frames taken with the shutter closed, rejecting the highest and lowest values in each pixel to remove cosmic-ray hits. We avoid combining too many frames: the more frames there are, the more likely it is that a given pixel is hit by a cosmic ray in two of them, so $N$ can be increased only if more extreme values are rejected as well. We estimate the error of the dark frame in each pixel, $\sigma_{ij}$, from the standard deviation of the truncated sample:
\begin{equation}
\sigma_{ij} = C(N)\sqrt{\frac{\sum\limits_{k=1}^{K}(u_{ij}^k-\overline{u}_{ij})^2}{K-1}},
\end{equation}
where $u_{ij}^k$ are the values in the pixel with indices $i$ and $j,$ excluding the maximum and minimum, which reduces the sample size by 2: $K=N-2.$ Here $\overline{u}_{ij}$ is the mean of the truncated sample, and $C(N)$ is a correction factor that accounts for the finite sample size and the two-sided truncation. We determined $C(N)$ from numerical simulations; it can be approximated by
$\log_{10} (C-1) = -0.274x^3+1.265x^2-2.710x+1.349,$ where $x={\log_{10}}N.$

\begin{figure}
\centering
\includegraphics[width=\hsize]{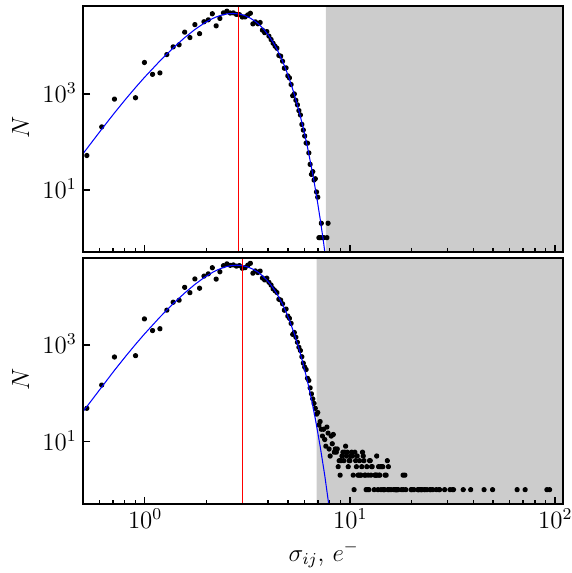}
      \caption{Histogram of $\sigma_{ij}$ measured from 10 exposures in the red channel (points) for zero exposure time (upper panel) and for a 20-minute dark exposure (lower panel). The bin width is 0.1. The blue curve is the theoretical distribution of $\sigma_{ij}$ for Gaussian noise. Pixels corresponding to the points in the shaded area are classified as having enhanced noise; all other pixels are taken to belong to a single distribution with a mean of $\sigma=2.86e^{-}$ in the upper panel and $\sigma=3.00e^{-}$ in the lower panel (red lines).}
         \label{fig:dark_hist}
\end{figure}

Because the error estimate $\sigma_{ij}$ is computed from the random values $u_{ij}^k,$ it is itself a random variable and can by chance be too low or too high. To reduce this effect, we analyze the histogram of the errors; Fig.\,\ref{fig:dark_hist} shows examples for the shortest and longest exposure times. For normally distributed noise, such a histogram could be derived from the $\chi^2$ distribution, but truncating the sample distorts this distribution noticeably. We therefore simulated the expected shape, which is also plotted in the figure. The comparison shows that most pixels are consistent with a normal distribution with a single parameter $\sigma_0$.
We treat the pixels that fall within this distribution as normal and assign them all the same error, equal to the mean noise $\sigma_0$. The remaining pixels, which form a long tail, have enhanced noise. Formally, we place the boundary at the value of $\sigma$ at which the observed number of pixels is twice that expected for a normal distribution (see Fig.\,\ref{fig:dark_hist}). The number of noisy pixels grows with exposure time: there may be none at all at zero exposure, whereas a 1200~s exposure typically has $500-1500$ of them on the $2048\times512$ CCD. For these pixels we adopt the measured standard deviation $\sigma_{ij}$ as the noise estimate. These errors, together with those from the other reduction steps, are later used to compute weights, so that noisy pixels receive a lower weight than normal ones when the spectrum is extracted.

\subsubsection{Hot pixels}
Pixels with a persistently high signal, known as hot pixels, remain in the averaged dark frame. In our experience, such pixels can become normal over time, while normal pixels can become hot. To reduce this effect, the dark frames must be kept up to date. In practice, we retake them every 2--3 months, or whenever the old dark frame no longer compensates for the hot pixels. The hottest pixels (more than $100\sigma_0$ above the background) are also the noisiest. The converse is not true: noisy pixels can have an ordinary signal level, i.e. they may not be hot.

\subsubsection{Persistence}
The CCD of the TDS B channel suffers from persistence: after a bright source has been observed, its imprint is visible in subsequent frames. On average, the excess immediately after illumination is about 2$e^-$ per pixel in a 20-minute exposure, and the characteristic decay time is $\sim1$ day. Persistence is not uniform across the frame: in the B channel, a band $\approx100${\AA} wide with reduced persistence crosses the CCD at $\lambda<4600$\AA. This can noticeably distort the spectrum of a faint object if it is the first to be observed after the instrument has been idle for a long time: a spurious emission bump appears where the band crosses the spectrum, which for objects at the center of the slit is at $\lambda\approx4000${\AA}. To eliminate this effect, the persistence must be kept at a constant level. We therefore take flat-field frames before observations begin, as well as during them. We also interleave dark frames with flat-field frames, so that the persistence is the same in the science and dark frames.

\subsubsection{Dark-frame subtraction}
The dark frame to be subtracted is obtained by interpolating the averaged dark frames with exposure times $T_1$ and $T_2$ to the required exposure time $T$. In most cases no interpolation is needed, since frames are taken with standard exposure times of 0, 5, 10 and 20~min. The error of the interpolated frame is
\begin{equation}
\begin{split}
\sigma^2 &= (1-\xi)^2\sigma^2_1+\xi^2\sigma^2_2, \\
\xi &= \frac{T-T_1}{T_2-T_1}.
\end{split}
\end{equation}
After dark subtraction, the error of a frame is
\begin{equation}
\sigma^2_d = \sigma^2\left( 1+\frac{1}{N}\right),
\label{eq:errdark}
\end{equation}
where the first term represents the noise in the frame itself and the second is the error of the subtracted mean dark frame, which is smaller by a factor of $\sqrt N$.

The cameras have three readout modes: slow, which reads out the whole CCD in 21~s with $\sigma_0\approx3e^-;$ medium, with 1~s and $\sigma_0\approx7e^-;$ and fast, with 0.3~s and $\sigma_0\approx11e^-.$ We normally take dark frames only in the slow mode. The medium mode is a sensible choice for calibration frames and spectra of very bright objects: the difference in readout noise then matters little, since for bright objects the Poisson noise of the object itself dominates.

After dark subtraction, cosmic-ray hits can be removed from the frame with LAcosmic \citep{2001PASP..113.1420V}, but this procedure often needs careful tuning to avoid damaging the spectrum of the object. Such damage can occur in bright lines and, in good seeing, even in the continuum. The procedure is safer for faint objects, but weak cosmic-ray hits still remain. We therefore regard this step as optional and, in any case, only as a preliminary cleaning. Cosmic-ray hits can be removed more carefully in two ways: by comparing several frames or, for point sources, by analyzing the spatial profile of the spectrum.

\subsection{Nonlinear effects}
\label{sect:nonlin_eff}
The cameras are equipped with iris shutters. Because the actuation time is finite, the edges of the frame receive a shorter exposure than the center. The characteristic actuation time of the shutter is 0.05~s, so the effect matters only for short exposures. By comparing flat-field frames with different exposure times ($0.5-10$~s), we computed a correction map for each channel, which is applied to the observed counts after dark subtraction. With this correction, the exposure time is accurate to better than 3~ms across the frame.

Nonlinearity caused by saturation sets in when the accumulated signal exceeds 62\,000 counts (before dark subtraction). We found no noticeable nonlinearity within the working range.

\subsection{Wavelength calibration and instrumental profile}
\label{sect:wave}
\begin{figure*}
\centering
\includegraphics[width=\hsize]{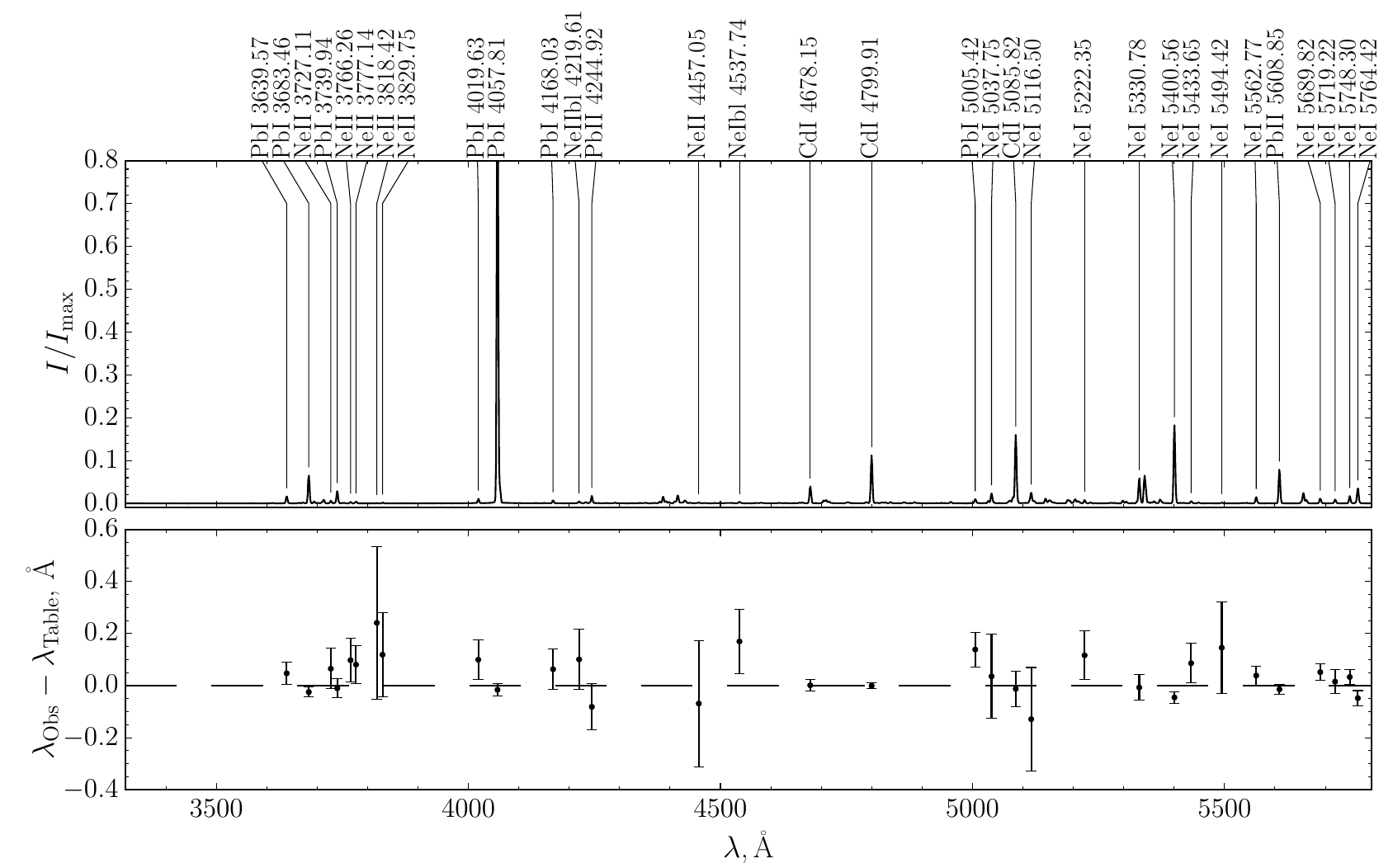}
      \caption{Spectrum of the calibration lamp in the B channel with the $1\arcsec$ slit. The lines used to construct the dispersion curve are marked. The lower panel shows the deviations of the observed line positions in the calibrated one-dimensional spectrum from their tabulated values.}
         \label{fig:lampB}
\end{figure*}
\begin{figure*}
\centering
\includegraphics[width=\hsize]{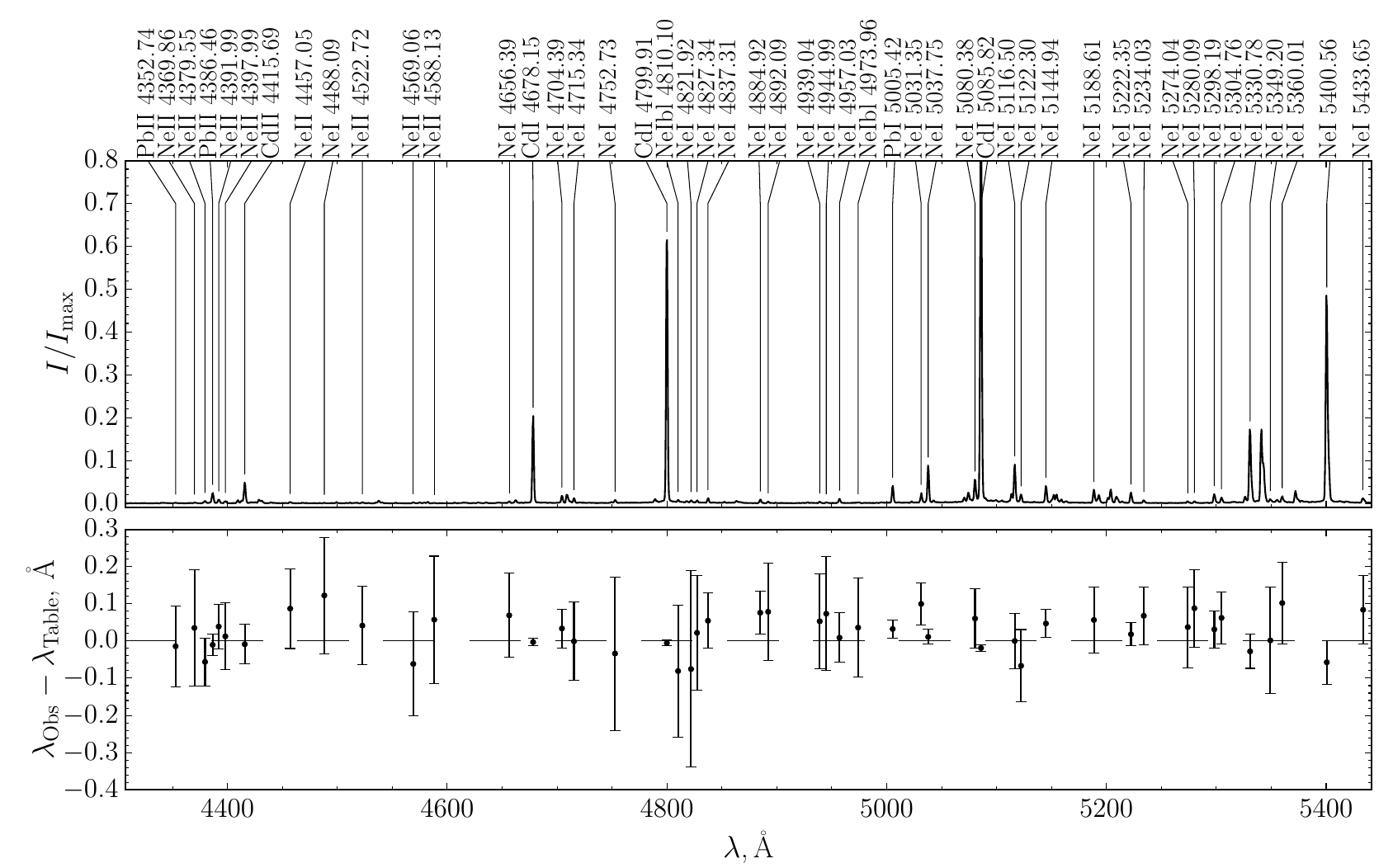}
      \caption{Same as Fig.\,\ref{fig:lampB}, but for the G channel.}
         \label{fig:lampG}
\end{figure*}
\begin{figure*}
\centering
\includegraphics[width=\hsize]{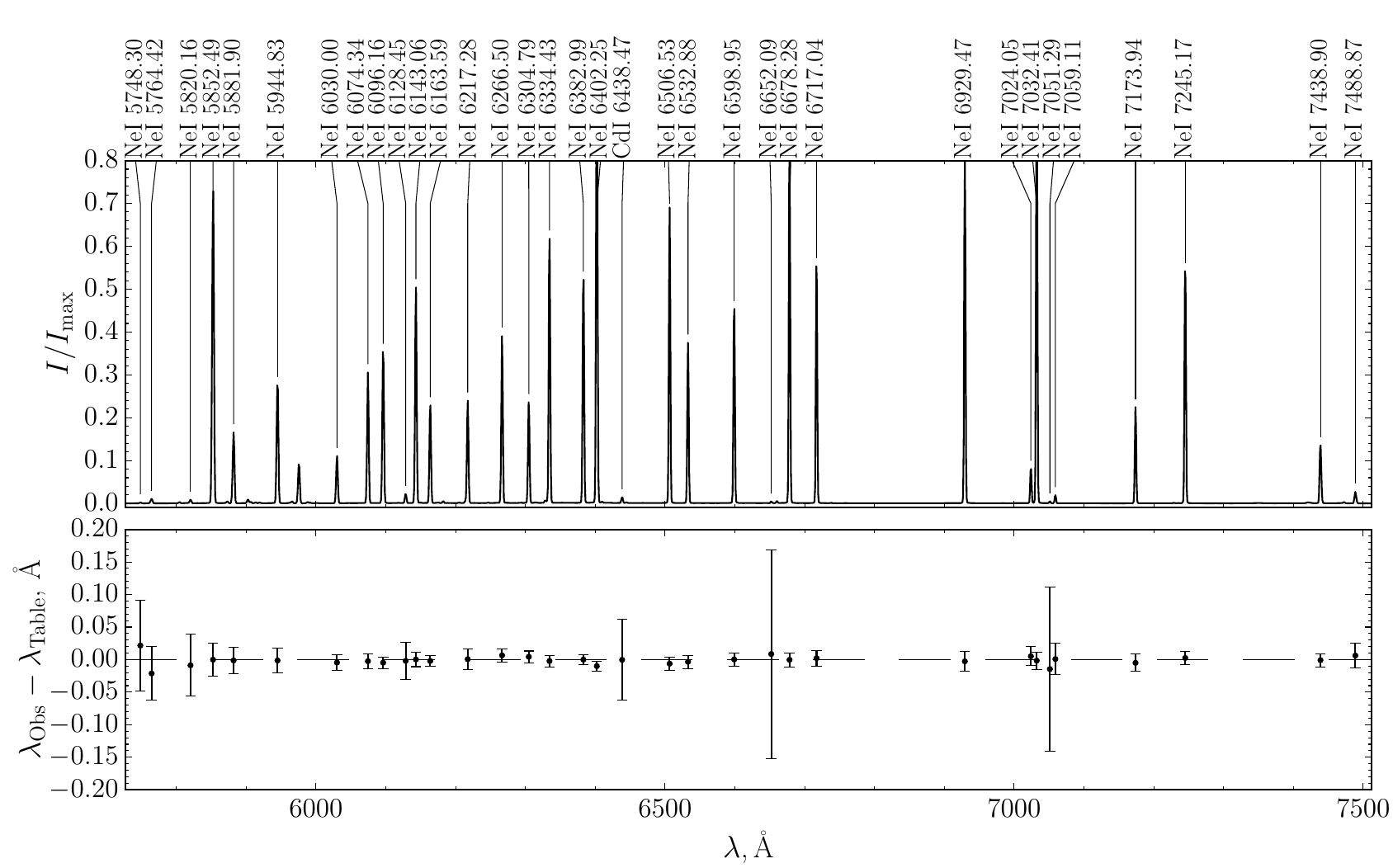}
      \caption{Same as Fig.\,\ref{fig:lampB}, but for the R channel.}
         \label{fig:lampR}
\end{figure*}

We calibrate the wavelengths with a hollow-cathode lamp, using lines of Ne, Pb and Cd. The overall line intensity differs considerably between the B and R channels, so we use different exposure times: $5\times100$~s for the B channel, $5\times200$~s for G and $5\times10$~s for R. In the B and G channels the lamp spectrum contains many lines, but blending makes them difficult to use for calibration. The red-channel spectrum is dominated by strong neon lines. We represent the two-dimensional dispersion relation by a polynomial:
\begin{equation}
\lambda(x,y) = \sum\limits_{i=0}^{m}\sum\limits_{j=0}^{n} C_{ij}x^iy^j,    \label{eq:disp}
\end{equation}
where the line positions $x$ in each CCD row $y$ are measured by fitting a Gaussian to the line profile. The polynomial coefficients are found by least squares with weights $\sigma_{\lambda}^{-2}.$ The error of the line position on the wavelength scale, $\sigma_{\lambda}$, is unknown until the coefficients $C_{ij}$ have been found, so we compute the weights from the error on the pixel scale, $\sigma_{x}$, which is proportional to $\sigma_{\lambda}$ to sufficient accuracy because $\lambda(x)$ is almost linear. We use $m=5$ for the B and G channels and $m=7$ for the R channel; $n=2$ for all channels.

Once the dispersion relation is applied to a frame, every pixel has its own wavelength. Rows with different wavelength grids cannot be compared or combined, which greatly complicates further analysis of the spectrum. A simple solution is to resample all rows onto a common wavelength grid; we choose a uniform grid with a step equal to the mean step of the original one. We linearly interpolate the pixel values and their estimated variances onto this grid:
\begin{equation}
    u_{i}=(1-\xi)u_{k}+\xi u_{k+1},
    \label{eq:wcalib}
\end{equation}
\begin{equation}
    \sigma_{i}^2=(1-\xi)^2\sigma_{k}^2+\xi^2\sigma_{k+1}^2,
    \label{eq:ewcalib}
\end{equation}
where $u$ and $\sigma$ are the pixel value and its error, $i$ and $k$ are the indices in the new and old grids, and $\xi$ is the fractional distance of the new grid node from the nearest original node to its left (with index $k$).
Interpolation, however, has two unavoidable consequences. First, the data are smoothed unevenly, since $\xi$ varies periodically between 0 and 1. Second, noise in one pixel spreads into its neighbor.

\begin{figure}
\centering
\includegraphics[width=\hsize]{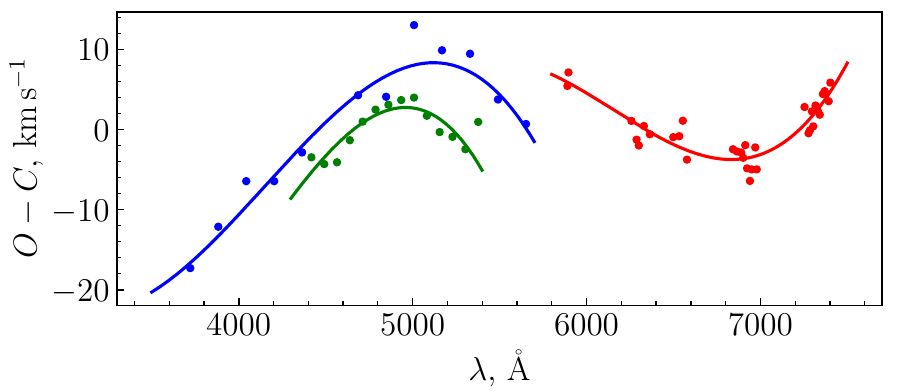}
      \caption{Shape of the wavelength corrections on the velocity scale for the B, G and R channels (blue, green and red, respectively). Points are measurements; curves are the polynomial fits that we apply. Positive velocities mean that the measured wavelengths are redshifted relative to their true values.}
         \label{fig:wavecorr}
\end{figure}

Figs.\,\ref{fig:lampB}, \ref{fig:lampG} and \ref{fig:lampR} show one-dimensional spectra in each channel, with the lines used for calibration marked. The calibration is most precise in the red channel (root mean square deviation, RMSD, $\sim0.01${\AA} or $\sim0.5$\,{\kms}). In practice, however, the observed positions of lines in the spectra of celestial objects deviate systematically from those expected. The simplest way to detect and study these deviations is to use night-sky lines, many of which fall within the range of the red channel. Systematic deviations are also present in the blue channel, but since there are no sky lines in the blue region, we study them using the spectrum of the twilight sky, whose lines can be reproduced with the solar spectrum. Fig.\,\ref{fig:wavecorr} shows the deviations of the observed line positions from the expected ones. Repeated measurements show that these deviations are stable in time and can be taken into account when calibrating the frames.

In addition to these systematic deviations, the wavelength scale must be corrected for instrument deformations caused by changes in orientation and temperature. We make this correction using sky lines, assuming that the deformations shift the spectrum on the CCD as a whole. Using the dispersion relation, we convert the measured wavelength shifts of the lines into linear shifts in pixels, average them, and convert the result back into wavelength corrections, which we apply to the calibration. In the B channel this correction relies on a single line, 5577{\AA}, which is clearly visible in exposures of 30~s or longer. In the R channel, only the [O\,I] 6300 and 6364{\AA} lines can be used for exposures of 60 to 300~s. Exposures longer than 300~s contain enough sky emission lines to check the quality of the correction easily and to introduce an additional nonlinear correction. The typical RMSD of the sky lines in the R channel is $3-5$\,{\kms}.

Because the wavelengths are corrected using sky lines, the same calibration frames can be used for a long time. We consider the lamp calibrations out of date when they no longer serve their main purpose: a two-dimensional calibration of the frame after which each image column corresponds to a single wavelength. This condition is easy to check with sky emission lines, which must appear straight in the calibrated frames. New calibrations are usually needed when the instrument has been remounted.

Taking new calibration frames is complicated by the need to compute new corrections at the same time. The B-channel lamp spectrum must therefore be taken immediately before or after a twilight-sky spectrum, with the telescope in the same position, and the R-channel lamp spectrum must be taken together with a 20-minute exposure of the night sky.

Corrections for the G channel can be computed in the same way as for the B channel. However, there are no bright sky lines in the G channel, so the shift of the calibration due to deformations can be compensated for only by taking a lamp spectrum before and/or after the object. During long spectroscopic monitoring, a lamp spectrum should be taken every $15-30$ minutes.

Accurate wavelength calibration is impossible for spectra taken with the $10\arcsec$ slit, since the wavelength scale depends on the position of the object within the slit. We reduce frames taken with the $10\arcsec$ slit using the calibration frames for the $1\arcsec$ slit, accounting for the offset between the slit centers, which is $\approx10$ pixels.

\begin{figure}
\centering
\includegraphics[width=\hsize]{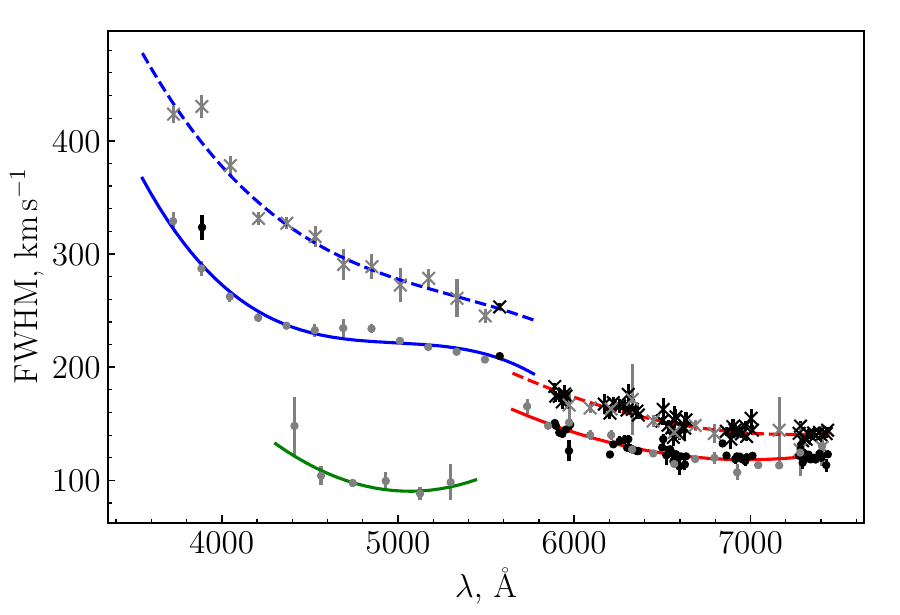}
      \caption{FWHM of the instrumental profile in the different channels when starlight fills the full width of the slit. Black markers are measurements from sky emission lines; gray markers are measurements from the absorption spectrum of the twilight sky. All the measurements are given with error bars. The curves show fits for the B channel (blue), the R channel (red) and the G channel (green). Dots and solid lines are for the $1\arcsec$ slit; crosses and dashed lines are for the $1\farcs5$ slit.}
         \label{fig:resolution}
\end{figure}

Fig.\,\ref{fig:resolution} shows the width of the instrumental profile for a slit that is fully and uniformly filled with light from the object. If the slit width is only partly filled, the resolution can be better, but the wavelengths are then shifted according to the offset of the point source from the slit center. Observations that require accurate wavelengths should therefore be made when the stellar images are strongly blurred (by poor seeing or defocusing), with a narrow slit and exposures long enough both to average the stellar image over the slit and to make the sky lines visible in the spectrum.

\subsection{Flat field}
\label{sect:flat}

Computing the flat field is an intermediate step in the more general task of determining the sensitivity of the instrument in each pixel, $s(x,y)$. It is convenient to split $s(x,y)$ into two factors, $s(x,y) = F(x,y)C(x)$. The factor $F(x,y)$ contains all of the variation along the slit (the $y$ axis) and the small-scale (high-frequency) sensitivity variations along the dispersion (the $x$ axis). The latter include the pixel-to-pixel sensitivity and fringes, which in our case are present in the red channel. Fringes result from the interference of light within a back-illuminated CCD. In our case, it is the monochromatic light of the object itself that interferes, whereas in direct images of the sky it is the monochromatic light of sky emission lines. The effect of fringes is therefore multiplicative in spectra but additive in sky images.

The large-scale (low-frequency) sensitivity variations along the dispersion go into the factor $C(x)$ and are determined when the instrument is calibrated with standard stars.
We compute $F(x,y)$ from a wavelength-calibrated frame $u(x,y)$ containing the spectrum of a set of LEDs (the continuum calibration source):
\begin{equation}
F(x,y) = \frac{u(x,y)}{u^*(x)},
\label{eq:flat}
\end{equation}
where $u^*(x)$ is the lamp spectrum after taking the median over $y$ and smoothing along $x$. The degree of smoothing along $x$ depends on the shape of the spectrum: the smoother the lamp spectrum, the more heavily it can be smoothed and the lower the frequencies that are included in $F(x,y).$ We choose the boundary between low and high frequencies so that spectral features of the lamp do not enter $F(x,y),$ since they would then have to be corrected at the standard-star calibration stage. In the B channel, the spectra of several LEDs add up to a very uneven spectrum, so we include only the highest-frequency component, smoothing with a five-pixel moving average. In the G and R channels, the lamp spectrum is very smooth and can be fitted with a spline, so that the flat field $F(x,y)$ also includes the fringes seen in the R channel.

Fringes can be removed in this way only for narrow slits. A flat field taken with a wide slit does not remove fringes from the spectrum of a point source, because the lamp illuminates the whole slit uniformly, whereas the object illuminates only part of it (which is the point of using a wide slit). The interference pattern from the lamp is therefore more blurred than that from the object. In wide-slit observations, fringes can be reduced only with a standard star, provided that the object and the standard are at the same position in the slit (both along and across it) and that the seeing does not change.

\begin{figure*}
\centering
\includegraphics[width=\hsize]{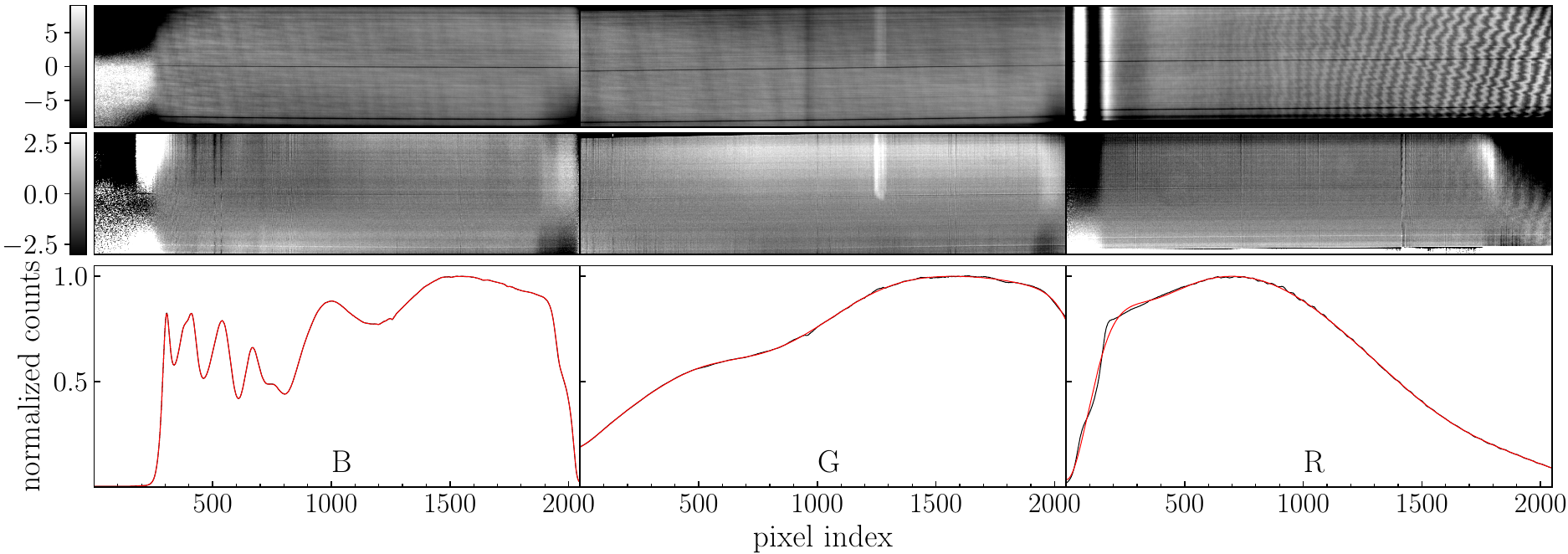}
      \caption{Flat field for the $1\arcsec$ slit in July 2024. Upper row: deviation of the flat field from 1, in \%. Middle row: relative systematic deviation of the lamp flat field, computed from the twilight sky, in \%. Glare with an amplitude of about 1\% is seen in the G channel. The vertical artifacts are residuals of spectral lines caused by the variation of the instrumental profile along the slit. The narrow horizontal lines are traces of dust particles on the slit. Lower row: median (black line) and smoothed ($u^*(x),$ red line) lamp spectra in the different channels. All deviations of the black curve from the red one are included in the flat field $F(x,y)$, so after flat-field correction the response curve of the spectrograph is a smooth function $C(x)$, which is determined from a standard star.} \label{fig:flat}
\end{figure*}

For each frame we compute the error in every pixel (in ADU), which includes the dark noise $\sigma_d$ (see Eq.~\ref{eq:errdark}) and the Poisson noise:
\begin{equation}
\sigma_{ff}^2=\sigma_d^2 + u/g,
\end{equation}
where $g\approx0.95$\,$e^{-}/{\rm ADU}$ is the gain of the CCD. We usually take $3-5$ flat-field frames with exposure times of 2 and 3~s for the $1\farcs5$ and $1\arcsec$ slits, respectively. The functions $F(x,y)$ computed from the individual flat fields are averaged with weights $w_i=\sigma_i^{-2}$:
\begin{equation}
  \overline{F}(x,y) = \frac{\sum F_i(x,y) w_i(x,y)}{\sum w_i(x,y)},
\end{equation}
\begin{equation}
  \sigma_{\overline{F}}^2(x,y) = \frac{1}{\sum w_i(x,y)}.
\end{equation}
When averaging, we assign values that deviate from the median by more than $5\sigma$ an error equal to the absolute value of the deviation. This lowers their weight and so eliminates any influence of cosmic-ray hits. The precision of the flat field is especially important for bright objects. For these, the random error of a flat field averaged over three frames introduces an error into the object spectrum that is about half the Poisson noise of the spectrum. In other words, flat-field noise contributes 10--20\% to the total error of the spectrum.

The LED lamp illuminates the slit non-uniformly, which produces a flat-field gradient of $\sim10$\% over the length of the slit. We calibrate this effect using the twilight-sky spectrum; the resulting correction to the flat field is approximately linear in $y$.

Fig.\,\ref{fig:flat} shows examples of flat fields in the different channels for the $1\arcsec$ slit. The accuracy of the flat fields can be studied using twilight-sky spectra. However, the light of the twilight sky is strongly polarized, unlike that of the calibration lamp, and the transmittance of the dichroic depends on polarization, as we have reliably established for its transition region. Fig.\,\ref{fig:flat} shows the relative deviation of the flux in the twilight-sky spectrum from a constant. The largest deviations (up to 2\%) occur at the ends of the slit and at the edges of the wavelength ranges. The deviations at the red ends of the channels are probably related to variable filling of the spectrograph pupil by light that has passed through the entrance slit, which affects the degree of vignetting in the camera lenses. This instrumental defect appears in all spectra, cannot be calibrated out, and is discussed in Section~\ref{sect:tc}.

Instrument deformations move the image of the slit on the CCD both along and across the dispersion, which shifts the shadows of dust particles on the slit relative to the detector. Flat-field frames must therefore be taken immediately before or after the object and, while during long monitoring they must be taken every 15 minutes. Science frames are matched to their flat fields by the telescope tracking identifier (trackid) in the header of the spectrum file; if several flat fields have the same identifier, the one closest in time is chosen. To correct a frame for the flat field, we simply divide it by $\overline{F}(x,y).$ The error of the corrected frame is computed by standard error propagation from the errors of the frame and the flat field.

\section{Spatial scale along the slit}
To measure the spatial scale, we aligned the slit with a pair of stars, HD275602 and HD275603, separated by $l=39\farcs5927\pm0\farcs0004$ (from Gaia data, allowing for proper motion and parallax; \citet{2023A&A...674A...1G}). We fitted the photocenter position of each spectrum with the function $a+b\lambda+c\lambda^2+d\lambda^{-2}$; the error of the resulting curve is $\lesssim0\farcs01$. Differential refraction is already noticeable at this precision, so we corrected for it using the formulae from \citet{2002moas.book.....K}:
\begin{equation}
\begin{split}
\Delta=\frac{l\cos\psi}{206265\arcsec}(1+\tan^2 z_0)\times\\
\times(57\farcs1-0\farcs2\tan^2 z_0)\times\\
\times(0.98282+5.981\times10^5\lambda^{-2})R(t,p),
\end{split}
\end{equation}
\begin{equation}
l_{\rm obs}^2 = l^2+\Delta^2-2\Delta l\cos\psi,
\end{equation}
where $l_{\rm obs}$ is the observed separation of the stars, $\psi$ is the angle between the slit and the vertical, $z_0$ is the zenith distance, $\lambda$ is the wavelength in {\AA}, and $R(t,p)$ accounts for the dependence on pressure and temperature. We measured the distance between the photocenters of the two stars with the pair centered at different heights $y$ along the slit. Dividing $l_{\rm obs}$ by the distance between the spectra in pixels gives the angular scale $\bar{s}(y)$ averaged over the interval between the stars, as a function of $y.$ For the TDS, this function is well fitted in both channels by a parabola, $\bar{s}(y)=\bar{a}+\bar{b}(y/\bar{y}_0-1)^2.$ Assuming that the local scale is also a parabola with its own parameters, $s(y)=a+b(y/y_0-1)^2$, we can solve the inverse problem and obtain
\begin{equation}
y_0=\bar{y}_0,\quad b=\bar{b},\quad a=\bar{a}-\frac{b}{12}\frac{d^2}{y_0^2},
\end{equation}
where $d\approx110$ is the distance between the stars in pixels.
The final local scale in the blue channel is
\begin{equation}
\begin{split}
s(y, \lambda)=&\left[0.3517+0.0014\left(\frac{y}{220}-1\right)^2\right]\times\\
&\times\left[1+0.1942\left(\frac{\lambda}{5200\text{\AA}}-1\right)^2\right]. \label{eq:scaleB}
\end{split}
\end{equation}
The measurements deviate from this fit by less than $3\times10^{-4}$ $\arcsec/$pixel over the whole range.

In the red channel the scale depends only very weakly on wavelength: the amplitude of the variation is smaller than or comparable to the measurement precision. We therefore neglect this dependence:
\begin{equation}
s(y) = 0.37133+0.00110\left(\frac{y}{266}-1\right)^2. \label{eq:scaleR}
\end{equation}
The deviations are smaller than $1.2\times10^{-4}$ $\arcsec/$pixel. We did not measure the scale in the G channel.

These fits and their quoted accuracy apply to November 2021, when the spectra were taken, but the fits can still be used for most purposes. Measuring distances along the slit to better than 0.5\% requires an up-to-date calibration.

\section{Reconstruction of two-dimensional profiles}
\label{sect:prof}
Before turning to spectral extraction, we describe an important auxiliary procedure: reconstructing a two-dimensional surface from its pixelated image. We use it in optimal extraction to recover the profile of the spectrum along the slit. The unknown function is a two-dimensional shape sampled by few pixels along one coordinate and by many along the other. The {\sc reduce} package uses a similar procedure, described in detail by \citet{pyReduce}. We nevertheless repeat the main steps here, because our implementation includes a further generalization that is absent in \citep{pyReduce}.

Let $f(x,y)$ be the unknown function and $F_{ij}$ its pixelated image, obtained by integrating $f(x,y)$ over the area of each pixel:
\begin{equation}
F_{ij}=\int\limits_{x_i-\frac{1}{2}}^{x_i+\frac{1}{2}}\int\limits_{y_j-\frac{1}{2}}^{y_j+\frac{1}{2}}f(x,y)dxdy. \label{eq:pixel}
\end{equation}
The observed pixelated image is noisy, and in practice our goal is to suppress the noise in the observed $F_{ij}$ rather than to find the unknown $f(x,y)$. As an intermediate step, however, we must find $f(x,y)$ itself, assuming that it is smooth in both coordinates, and then integrate it according to Eq.~\ref{eq:pixel}.

\begin{figure*}
\centering
\includegraphics[width=\hsize]{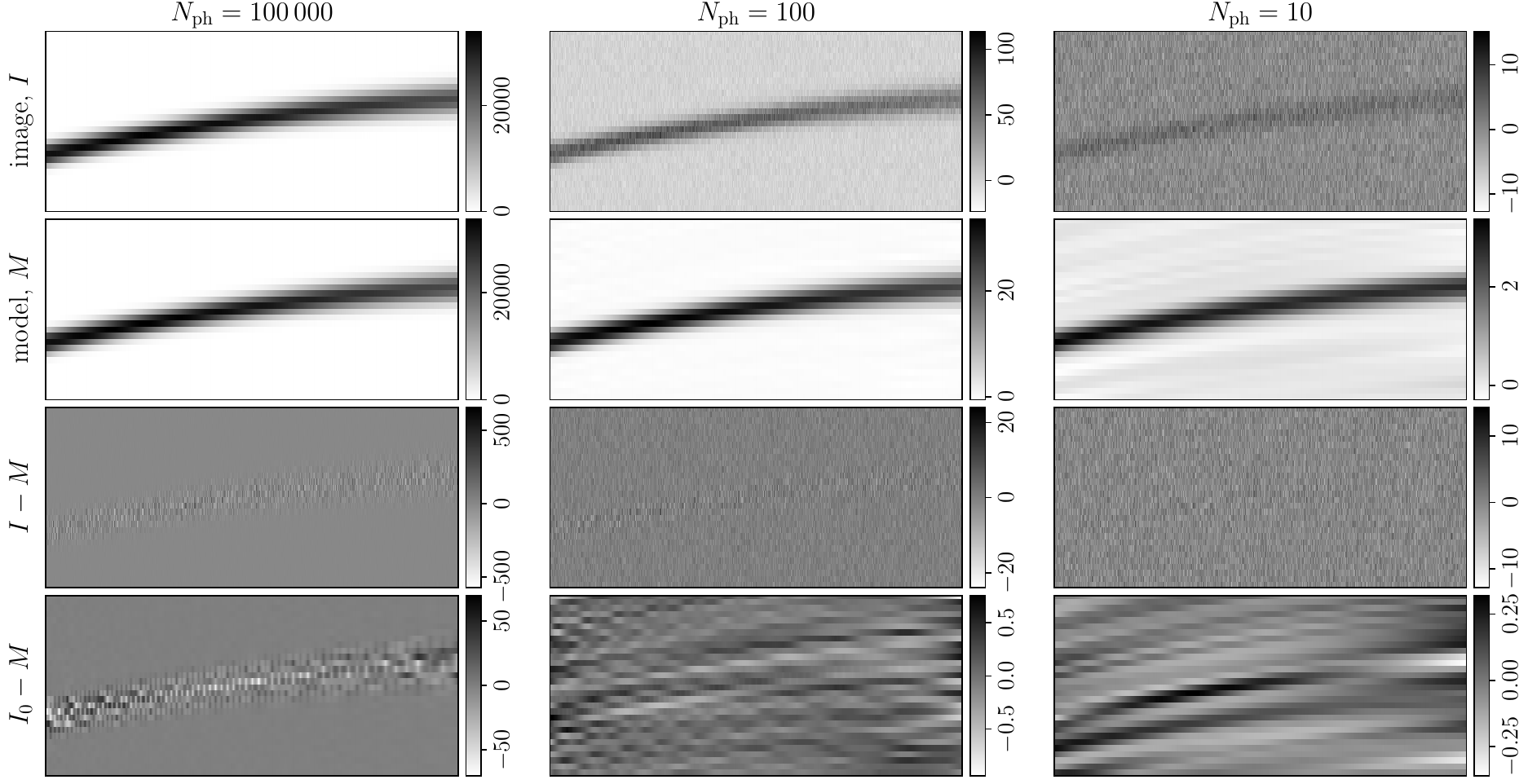}
      \caption{Accuracy of the spatial-profile reconstruction for spectra of different quality. The images are compressed horizontally for convenience. Top row (image, $I$): simulated observed spectrum for different numbers of photoelectrons per column of the spectrum, with Poisson noise and Gaussian noise with $\sigma=3$ added. Second row (model, $M$): reconstructed profile. Third row ($I-M$): difference between the image and the model. Bottom row ($I_0-M$): difference between the noise-free image and the model; since the original image $I_0$ is known exactly in the simulation, these panels show the systematic errors of the reconstructed image. The intensity scale, in detector counts, is given on the right.}
         \label{fig:solprof}
\end{figure*}

Fig.\,\ref{fig:solprof} shows what $f(x,y)$ typically looks like. It is a narrow profile (a few pixels wide) of arbitrary smooth shape, whose parameters and position along the $y$ axis change slowly.
Since the profile varies slowly along $x,$ we first consider the case in which it is constant:
$f(x,y)=p(y-y_c(x)).$

\begin{figure}
\centering
\includegraphics[width=\hsize]{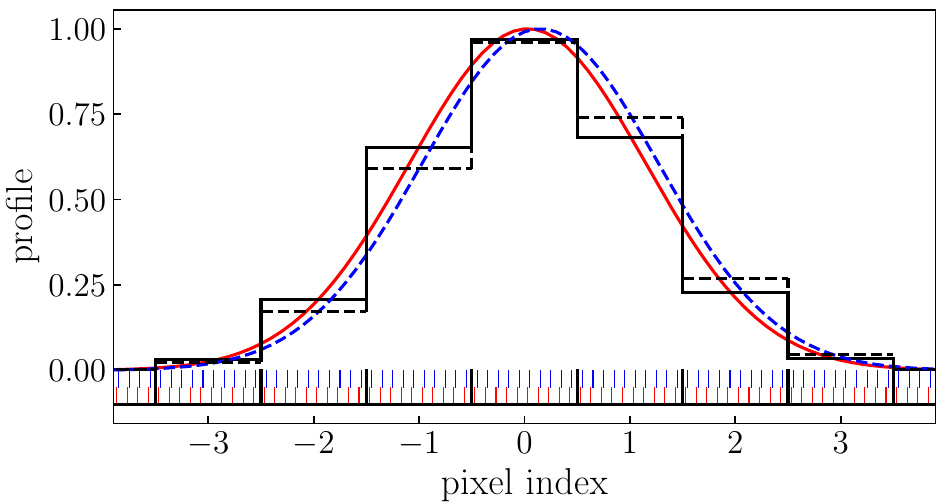}
      \caption{Column-to-column variation of the pixelated spatial profile. The profile function (red line) is defined on a fixed fine grid (red ticks); its pixelated representation is shown by the solid black line. Because the spectrum is tilted, in the adjacent column the same profile is shifted together with its grid (blue dashed line and blue grid) and has a different pixelated representation (black dashed line). The profile can be recovered by analyzing these differences between columns.}
         \label{fig:prof}
\end{figure}

We solve the problem numerically, so we also look for $p(y)$ on a pixel grid, but a finer one than the original (see Fig.\,\ref{fig:prof}). The integration in Eq.~\ref{eq:pixel} is then replaced by a sum:
\begin{equation}
F_{ij}=\sum\limits_{k=1}^Kp\left[y_k-y_c(x_i) \right]a_{jk}, \label{eq:pixelsum}
\end{equation}
where
\begin{equation}
a_{jk}=
\begin{cases}
s\xi, \text{ between $j-1$ and $j;$}\\
s,  \text{ inside pixel $j;$} \\
s(1-\xi), \text{ between $j$ and $j+1;$}\\
0,   \text{ outside pixel $j.$}\\
\end{cases}
\end{equation}
Here $s$ is the step of the new grid, and $\xi$ and $1-\xi$ are the fractions of a new-grid pixel at the boundaries of the original pixel.
If we flatten the two-dimensional array $F_{ij}$ into a one-dimensional vector, Eq.~\ref{eq:pixelsum} becomes a system of linear equations,
\begin{equation}
\mathrm{\mathbf{F}} = \mathrm{\mathbf{AP}} \label{eq:pixlineq},
\end{equation}
which we solve by least squares, with the weights given by the diagonal matrix $W_{ii}=\sigma_{i}^{-2}:$
\begin{equation}
\mathrm{\mathbf{P}} = \mathrm{\mathbf{C}}^{-1}\mathrm{\mathbf{A}}^{\rm T}\mathrm{\mathbf{WF}}, \label{eq:soleq}
\end{equation}
where
\begin{equation}
\mathrm{\mathbf{C}} = \mathrm{\mathbf{A}}^{\rm T}\mathrm{\mathbf{WA}}. \label{eq:coveq}
\end{equation}

The tilt of the profile with respect to the pixel grid is crucial. Because of it, the integration limits in Eq.~\ref{eq:pixel} and the weights in Eq.~\ref{eq:pixelsum} change continually, so even a profile of constant shape has a different pixelated representation in each column $i$ (see Fig.\,\ref{fig:prof}). This is what allows us to recover the profile at the subpixel level. If the profile axis were parallel to the pixel rows, the rows of $\mathrm{\mathbf{A}}$ would be the same for every column $i$, but our main task would then be trivial: averaging along the rows would be enough to suppress the noise in the profile. With a tilted profile, such averaging is not possible.

Noise is well known to make the solutions of inverse problems oscillate strongly. These oscillations can be eliminated by imposing a smoothness condition on the solution, which takes the explicit form
\begin{equation}
\sum\limits_{i, j}\frac{(F_{ij}^{obs}-F_{ij})^2}{\sigma_{ij}^2}+\alpha\sum\limits_{k=2}^{K}(p_{k}-p_{k-1})^2 \rightarrow min.
\end{equation}
In matrix form, the regularization term simply adds to $\mathrm{\mathbf{C}}$ a tridiagonal matrix with the regularization coefficient $2\alpha$ on the main diagonal (except for the first and last elements, which equal $\alpha$) and $-\alpha$ directly above and below it. With this term, the problem can be solved even when the profile is parallel to the pixel rows.

As stated at the outset, this solution assumes that the profile does not change along the dispersion. {\sc reduce} accounts for slow changes in the profile by dividing the spectrum into overlapping segments and averaging the results over them. We use a different approach, which goes back to \citet{Horne}, who computed the spatial profile as a set of polynomials along the dispersion, one for each row. The drawback of the original approach is that in good seeing, i.e. when there are few points across the profile, periodic artifacts appear in the shape of the spectrum. They arise because the profile crosses the pixel rows, which introduces periodic errors into its shape. Solving the inverse problem described above increases the number of points across the profile and suppresses these errors. We therefore combine the two approaches: we look for the profile on a subpixel grid in $y$, as in {\sc reduce}, and describe its variation along $x$ with polynomials, as in \citet{Horne}:
\begin{equation}
p_k = \sum\limits_{m=0}^n{q_{mk}(i-i_0)^m}.
\end{equation}
Eq.~\ref{eq:pixlineq} is then replaced by a similar equation for the polynomial coefficients $q:$
\begin{equation}
\mathrm{\mathbf{F}} = \mathrm{\mathbf{MQ}}, \label{eq:pixpoly}
\end{equation}
where the elements of $\mathrm{\mathbf{M}}$ are the products of the elements of
$\mathrm{\mathbf{A}}$ and all the powers of the column number $(i-i_0).$
We now require the polynomial coefficients, rather than the function itself, to be smooth:
\begin{equation}
\begin{split}
\sum\limits_{i,j} & \frac{(F_{ij}^{obs}-F_{ij})^2}{\sigma_{ij}^2}+ \\
& +\sum\limits_{m=0}^n\alpha_m\sum\limits_{k=2}^{K}(q_{mk}-q_{mk-1})^2 \rightarrow min.
\end{split}
\end{equation}
The degree of smoothness could be set separately for the coefficients of each power, but in practice we use a single regularization parameter $\alpha$ for all of them. For convenience, we express $\alpha$ through a dimensionless parameter $\alpha_0$ by normalizing it to the characteristic gradient of the profile, which we estimate from the mean width of the profile, FWHM, and its amplitude $A:$
\begin{equation}
\alpha  = \alpha_0 \frac{{\rm FWHM}^2}{A^2s^2 K}.
\end{equation}
The parameter $\alpha_0$ should be $\lesssim1$. In practice, we use values from $\sim0.01$ (high signal-to-noise ratio, SNR) to $\sim1$ (low SNR); most spectra are reduced with the default value $\alpha_0=0.3.$

What we actually need is not the coefficients $\mathrm{\mathbf{Q}}$ that define the profile, but a model of its pixelated image, which we obtain by substituting $\mathrm{\mathbf{Q}}$ into Eq.~\ref{eq:pixpoly}.

Finally, we turn to the function $y_c(x),$ which gives the position of the middle of the profile on the detector. Since the ``middle'' of a profile is a matter of convention, $y_c(x)$ can be defined in different ways. This ambiguity does not affect the result: any change in $y_c(x)$ is compensated for by a change in the solution that leaves its pixelated image the same. Formally, the problem could be solved even with $y_c(x)=const,$ but the solution would then be non-zero over more pixels in $y.$ This would increase the computing time, and the profile would change too rapidly along $x$ to be described by a polynomial of reasonable degree. We therefore compute $y_c(x)$ by fitting the centroid of the spatial profile with a function that accounts for the tilt of the spectrum relative to the detector rows and for the dependence of differential refraction on the wavelength $\lambda$:
\begin{equation}
y_c(x) = a+b\lambda+c\lambda^{-2},
\end{equation}
where we have used the linear relation between the pixel coordinate $x$ and $\lambda$ in a calibrated frame.

If the spatial profile is wide and its center shifts by much less than its width, the data can first be binned along $x$ to speed up the computation. This is needed, for example, when extracting spectra of bright objects that were deliberately moved along the slit to avoid saturation.

To test the algorithm, we simulated various spectral images with parameters close to those of spectra observed with the TDS. Fig.\,\ref{fig:solprof} shows examples for different signal levels, which we characterize by the total number of photoelectrons $N_{\rm ph}$ per pixel column of the spectrum. The simulated profile was the sum of two Gaussians whose width and separation vary smoothly. The resulting width of the spectrum is ${\rm FWHM}\sim3$ px, which would correspond to $\sim1\arcsec$ at the TDS scale. The reconstructed profile deviates from the input one by much less than the random noise.

\section{Extraction}
\subsection{Linear extraction}
In linear extraction (also called simple or aperture extraction), the background-subtracted counts are summed within a chosen aperture. Since the spectra are tilted with respect to the pixel rows, the aperture can be tilted as well. The background is measured in separate apertures, which are set manually on the frame; by default, these are two symmetric regions above and below the object. We usually take the background to be the median signal in these apertures, or the mean if cosmic-ray hits have already been removed. The background spectrum measured in this way is also used to compute the wavelength corrections from sky lines (see Section~\ref{sect:wave}).

\subsection{Optimal extraction}
\begin{figure*}
\centering
\includegraphics[width=\hsize]{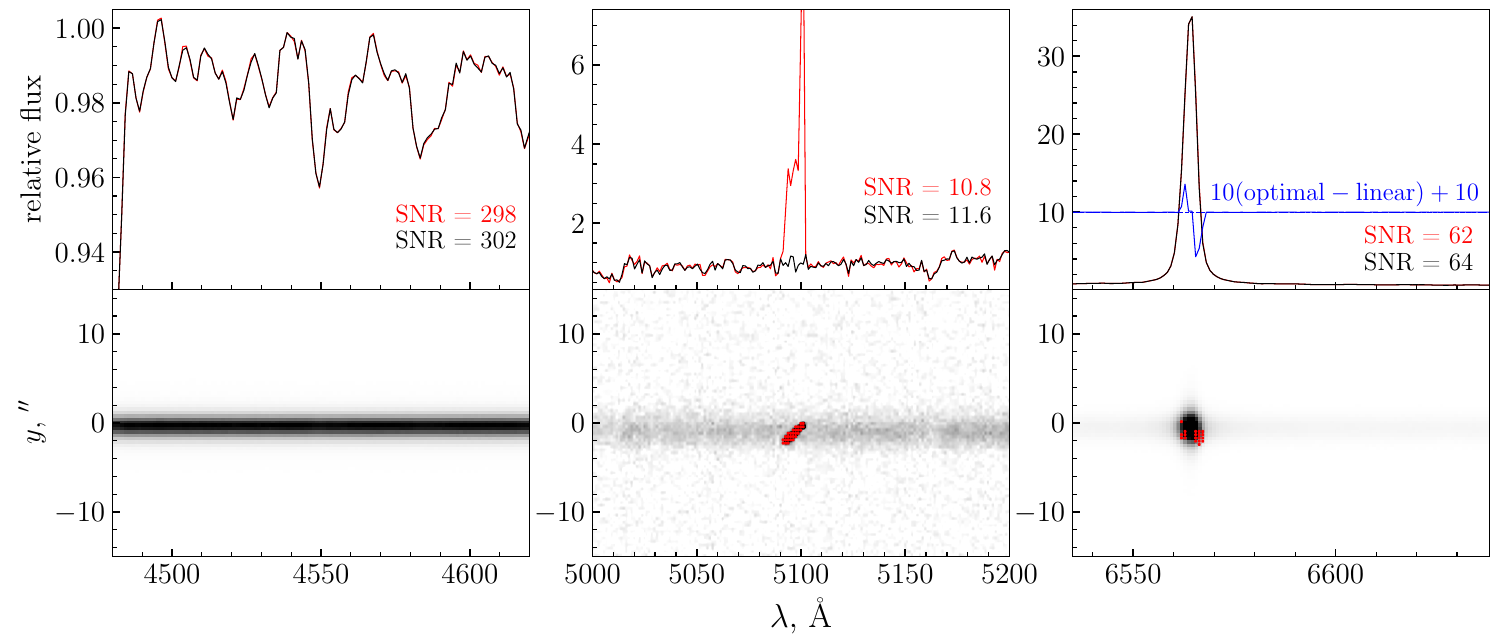}
      \caption{Comparison of linear (red curves) and optimal (black curves) extraction. Left to right: a spectrum with a high signal-to-noise ratio (SNR), a spectrum with a low SNR, and an example of pixels misclassified in a bright line. The spectrum in the middle panel contains a cosmic-ray hit that was successfully rejected by optimal extraction. Pixels were rejected using a $5\sigma$ criterion (red points). The blue curve in the right panel is the difference between the two spectra, multiplied by 10 and offset by 10. The median SNR is given for both methods.}
         \label{fig:simplopt}
\end{figure*}

For optimal extraction we follow \citet{Horne}, except that we compute the spatial profile as described in Section~\ref{sect:prof}. Once the spatial profile is known, we can reject pixels that do not fit it, most often because of cosmic-ray hits. A pixel is rejected if it deviates from the profile by more than $s\times\sigma,$ where $\sigma$ is the estimated noise in the pixel. To remove strong hits, $s$ should be reduced gradually, over successive iterations, from $10-20$ to $3-5.$ Fig.\,\ref{fig:simplopt} compares linear and optimal extraction. For the same aperture size, the two methods give the same fluxes, but the quality of the spectra differs. For bright objects ($\rm SNR\gtrsim30$), both methods can reach the same SNR, but linear extraction does not remove cosmic-ray hits, and its aperture must be chosen carefully to reduce the sky background noise without losing flux. For faint objects ($\rm SNR\lesssim30$), linear extraction gives a lower SNR than optimal extraction, by up to $30\%$ in the limit of $\rm SNR\sim1$. Since optimal extraction always gives a spectrum of equal or higher quality, we use it as the main method for all point-like sources, with the possible exception of those whose spectra contain narrow lines.

The reason is that optimal extraction has a fundamental limitation: when the stellar image is smaller than the slit width, a narrow spectral line has a different spatial profile from the continuum. The image of the line is then simply the image of the star formed by the telescope, which is bell-shaped, whereas the spatial profile of the continuum is the sum of many such monochromatic stellar images shifted along the dispersion. Because of this difference in shape, optimal extraction can mistake parts of the spectrum where the flux changes sharply, such as line wings or the edges of molecular bands, for cosmic-ray hits. Increasing $s$ helps to avoid such misclassification, but the weights in the line wings still ignore the difference between the profiles. In our experience, however, linear and optimal extraction give line profiles with no visible differences, provided that there are no false cosmic-ray detections. We monitor cosmic-ray detections in the interactive reduction program, and the number and coordinates of the rejected pixels are written to the output file.

Pixels can also be misclassified as cosmic-ray hits at the edges of each channel's wavelength range, where vignetting inside the instrument causes sharp changes in the throughput and in the shape of the spatial profile (see Section~\ref{sect:tc}). In these regions we use a profile model extrapolated from the rest of the detector.

\section{Flux calibration}
An extracted spectrum is given in detector counts per second per pixel. To convert it to physical units, we observe a star with a known flux $F_{\lambda}$, i.e. a spectrophotometric standard. In general, each detector pixel has its own sensitivity, and the throughput of the instrument varies both with wavelength and with the position of the object on the slit. As noted in Section~\ref{sect:flat}, the flat-field lamp accounts for part of the overall two-dimensional sensitivity function: the throughput variations along the slit and the high-frequency variations along the dispersion. The standard star provides all the remaining components at once: the overall normalization, the low-frequency sensitivity variations along the dispersion, and the atmospheric transmission curve in the lines and in the continuum.

The accuracy of stellar fluxes in physical units is limited by how accurately the primary standards (Vega and Sirius) are tied to laboratory sources, which is about 1\% (see \citet{2014PASP..126..711B} and the discussion and references therein). The shape of a spectrum can be calibrated about twice as accurately; the current approach to achieving this is to model the spectra of nearby hydrogen white dwarfs \citep{2026AJ....171..265S}.

We initially calibrated our spectra with the list of standards published on the ESO website\footnote{\url{https://www.eso.org/sci/observing/tools/standards/spectra/stanlis.html}},
but its quality proved to be uneven: some stars gave anomalous response curves (e.g. BD+47\,1133 and HR\,153). We later came to prefer the list of 32 stars from \citet{2022ApJS..263....1R}.

The highest photometric accuracy is achieved with a wide slit under stable atmospheric transparency. The true spectral shape can be obtained even under cloudy conditions when the object and the standard are observed at the same altitude, because absorption in clouds is grey to sufficient accuracy \citep{clouds}. The atmospheric extinction curve, however, cannot be recovered from several standards in cloudy weather.

\begin{figure}
\centering
\includegraphics[width=\hsize]{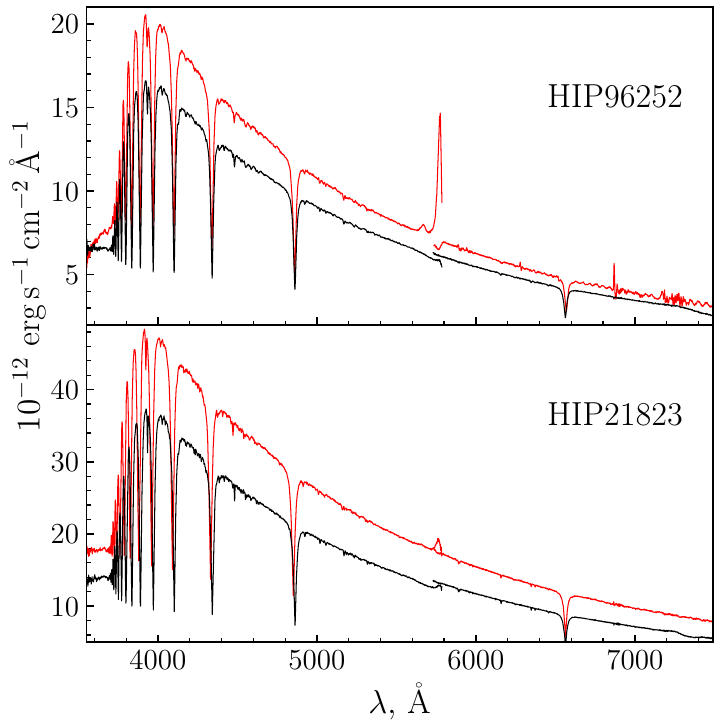}
      \caption{Comparison of spectra taken with the $10\arcsec$ slit (red curve) and the $1\arcsec$ slit (black curve). In the upper panel, the $10\arcsec$ spectrum shows artifacts caused by the different positions of the stars within the slit. In the lower panel, these artifacts are minimal. The $1\arcsec$ spectrum shows artifacts at the red ends of the wavelength ranges. The $1\arcsec$ spectrum lies lower because the slit losses were higher for the object than for the standard.}
         \label{fig:10vs1}
\end{figure}

Despite their good photometric accuracy, wide-slit observations have many drawbacks. The wavelength scale is tied to a particular position within the slit, and any offset of the object from this position shifts the entire calibration. In addition, tracking errors and variations in the shape of the stellar image change the line profiles. Because of these effects, telluric lines cannot be removed from the spectrum of the object. Moreover, with a wide slit the flat field does not remove fringes in the R channel. To minimize all these effects, the observer must place the object and the standard at exactly the same position within the slit, both along and across it. To obtain a spectrum that is well calibrated in both flux and wavelength, two observations are needed, one with a narrow slit and one with a wide slit. Fig.\,\ref{fig:10vs1} compares spectra taken with narrow and wide slits.

However accurate the standards are, absolute fluxes cannot be obtained with narrow slits, because the fraction of light that passes through the slit varies between the observations of the object and the standard. This relaxes the requirements on the photometric accuracy of the standards and gives more freedom in choosing comparison stars. In the following subsections we determine the uncertainty introduced by slit losses, describe a quick way to calibrate the spectrograph using the numerous bright A0V stars, and establish the spectrophotometric accuracy of these stars.

\subsection{Wavelength dependence of the slit transmission}
\label{sect:slit}
The narrowest slit is 0.1 mm ($1\arcsec$) wide, more than two orders of magnitude larger than the working wavelengths of the spectrograph, so the transmission of the slit itself does not depend on wavelength. This width is, however, comparable to the size of the stellar images, so part of the starlight does not pass through the slit. If these losses differ between the object and the standard, both the level and the shape of the spectrum are distorted. Atmospheric refraction can cause the largest losses, because it spreads the stellar image vertically into a small spectrum. A slit that is not vertical can be centered on any part of this dispersed image, and the parts at the edges of the slit and outside it are then strongly suppressed. Because the sensitivity of the slit-viewing camera peaks near the middle of the TDS working range ($\approx550$ nm), when the star is well centered on the slit the distortions usually affect the violet part of the spectrum, where atmospheric dispersion increases rapidly. To obtain an undistorted spectral shape, and even to measure radial velocities (see \citep{2008AstBu..63...70M}), it is therefore desirable, and at low altitudes critically important, to align the slit with the atmospheric dispersion, i.e. vertically. If we require the chromatic refraction over the working range of the spectrograph to be smaller than the slit width, observations at an arbitrary position angle are possible at altitudes above $53^\circ$ with the $1\arcsec$ slit and above $42^\circ$ with the $1\farcs5$ slit (calculated for a pressure of 0.77 atm and t=0$^\circ$C using the formulae from \citep{2002moas.book.....K}).

With a vertical slit, the shape of the resulting spectrum is close to the true one even though the losses differ between the object and the standard (see Fig.~\ref{fig:10vs1}). Nevertheless, a small chromatic effect may remain, because the size of the stellar images depends on wavelength as $\sim\lambda^{-0.2}.$ To see how large this effect is, we selected stars observed quasi-simultaneously with a narrow slit and the wide $10\arcsec$ slit at the same altitude (airmass difference less than 0.05) on a photometric night (flux variations between wide-slit exposures less than 1\%).

\begin{figure}
\centering
\includegraphics[width=\hsize]{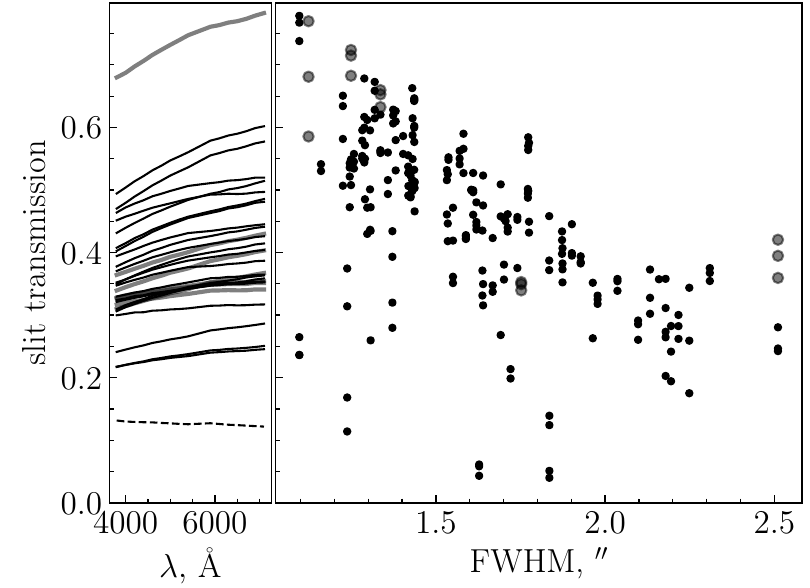}
      \caption{Transmission of the $1\arcsec$ slit. Left: examples of the slit transmission as a function of wavelength. Thin black lines are for the $1\arcsec$ slit; thick gray lines are for the $1\farcs5$ slit. The dashed line is an example of the opposite trend with wavelength. Right: slit transmission at $\lambda6500${\AA} as a function of the width of the spectrum at $\lambda6500${\AA}, which is a measure of the seeing. Black points are for the $1\arcsec$ slit; gray circles are for the $1\farcs5$ slit. We take $2-3$ frames per pointing, so each FWHM value always corresponds to several points.}
         \label{fig:slabs}
\end{figure}

\begin{figure}
\centering
\includegraphics[width=\hsize]{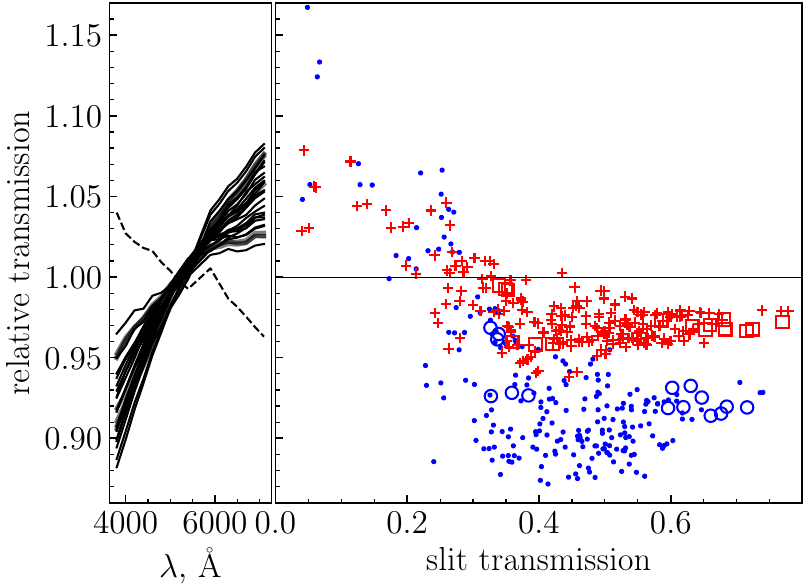}
      \caption{Color effect of the slit. Left: the curves from Fig.\,\ref{fig:slabs}, normalized to their mean to make the color dependence easier to compare. Right: ratios of the slit transmission at $\lambda4000${\AA} to that at $\lambda5600${\AA} for the blue channel (blue points) and at $\lambda5900${\AA} to that at $\lambda7100${\AA} for the red channel (red crosses). Blue circles and red squares are for the blue and red channels, respectively, with the $1\farcs5$ slit.}
         \label{fig:slcol}
\end{figure}

If we assume that the $10\arcsec$ slit transmits all the light (in fact, several per cent may be lost even at this width, but this is much less than the losses on narrow slits), the transmission of a narrow slit is the ratio of the background-subtracted counts in the narrow-slit and wide-slit spectra. We corrected for the small difference in airmass using the atmospheric transmission curve (see Section~\ref{sect:phot}). Fig.\,\ref{fig:slabs} shows these ratios. The transmission increases with wavelength, which is consistent with the better seeing at longer wavelengths. The trend reverses when the slit losses are large because the object has been positioned out of the slit. The right panel of the same figure shows how the transmission varies with seeing. Fig.\,\ref{fig:slcol} quantifies the observed slope of the slit transmission in each channel. We show the channels separately because exposures in different channels were often not simultaneous or had different exposure times, so the losses in them differ. The overall wavelength trend of the slit transmission is corrected for when the object spectrum is calibrated with the standard, so in practice only the ratio of the slit transmissions during the observations of the object and the standard matters. The resulting error in the overall flux can therefore be estimated from the scatter of the points in Fig.\,\ref{fig:slabs}. In most cases it is $<40$\% for the $1\arcsec$ slit, if we disregard cases in which the object was outside the slit because of centering errors during pointing and guiding. The accuracy should be somewhat better for the $1\farcs5$ slit, since it is easier to place an object in a wider slit and the object leaves the slit less often; however, we have few simultaneous observations with the $1\farcs5$ and $10\arcsec$ slits. Similar reasoning applies to the color dependence of the slit transmission. If the star is in the slit, the error in the ratio of the fluxes at $\lambda4000${\AA} and $\lambda7000${\AA} is $<10$\% (see the left panel of Fig.\,\ref{fig:slcol}; the right panel shows each channel in more detail and is based on more observations). Fig.\,\ref{fig:slcol} also shows how the spectral slope of the transmission changes as the object leaves the slit: the ratio rises when the transmission drops below $\approx0.35.$ A similar color change in the transmission when a star was deliberately moved out of the slit is reported in \citep{2023AstBu..78..325M}.

\subsection{Calibration of narrow-slit spectra}
\label{sect:tc}

The widely used spectra of standards (e.g. from \citet{2022ApJS..263....1R}, the ESO list and the CALSPEC list\footnote{\url{https://archive.stsci.edu/hlsps/reference-atlases/cdbs/current_calspec/}}) are generally tabulated with a wavelength step of 2 to 50{\AA}. This is much coarser than the TDS resolution, so we can account for the other components but cannot compute the transmission in atmospheric spectral lines. For most tasks this is not enough: telluric absorption lines cover almost the entire R channel. To compute the atmospheric transmission in the lines, we need to know the extra-atmospheric spectra of the standards at the resolution of the TDS. Theoretical spectra can provide this, as is done in constructing the system of spectrophotometric standards based on white dwarfs \citep{2026AJ....171..265S}. Synthetic spectra can be computed in a similar way for other stars; in particular, we found that synthetic models can describe the spectra of late B and early A stars quite well if they show no signs of chemical peculiarity.

Hotter stars may be difficult to model because of non-LTE effects, while the spectra of cooler stars are crowded with metal lines that must be treated carefully. This is difficult for two reasons. First, it requires a realistic model atmosphere with many unknown parameters. Second, to convolve the theoretical spectrum to the observed resolution, we must know the instrumental profile, which varies over the wavelength range and depends on the seeing, the position of the star on the slit and other factors. The more strong lines a spectrum contains, the more artifacts arise from imperfect knowledge of the instrumental profile. We therefore settled on stars with spectral types around A0V, in which the only such lines are those of hydrogen. A problem with any theoretical spectrum is that it does not include the transmission of the interstellar medium, which not only distorts the overall shape of the spectrum but also adds interstellar lines, in particular Na\,I, K\,I and Ca\,II, as well as numerous diffuse interstellar bands (DIBs). Model-based standards must therefore have low extinction.

With this in mind, we compiled our own list of telluric standards. We required candidate stars to have a spectral type of A0V without additional indices (n, s, p, etc.); a color close to intrinsic for this type; no signs of binarity, variability or other peculiarities; a luminosity typical of A0V; and no neighboring objects that could fall into the slit or interfere with pointing.

The initial sample contained all A0V stars brighter than $V=15^m$ in the SIMBAD database \citep{wenger_simbad_2000}. From Hipparcos \citep{perryman_hipparcos_1997} and 2MASS \citep{skrutskie_two_2006} photometry we computed their color excesses relative to the intrinsic A0V colors $(B-V)_0=-0.02$ and $(J-K)_0=0.01$ \citep{straizys_multicolor_1977}, and kept stars with $|E(B-V)|<0.1^m$ and $|E(J-K)|<0.05^m$. Of the objects with a type given in SIMBAD\footnote{\url{http://simbad.u-strasbg.fr/}}, we kept only those classified as Star or High Proper Motion Star; objects of types such as Emission-line Star, Eclipsing Binary and Young Stellar Object were excluded. To reject stars of other types misclassified as A0V (e.g. reddened B8--B9\,V stars), we used Gaia parallaxes \citep{gaia_collaboration_gaia_2016} to compute the absolute magnitude $M_V$, corrected for interstellar extinction, and included stars with $-0.5^m<M_V<1.5^m$. Finally, we excluded stars that have any other SIMBAD object within a radius of $25\arcsec$. This radius is deliberately larger than the width of the widest TDS slit ($10\arcsec$), to allow for coordinate errors and scattered light. We also excluded stars that have a star brighter than $V_{\rm cand}+1.5^m$ within $1\farcm5$, i.e. in the field of the slit-viewing camera. This prevents the wrong star from being placed on the slit.

After a declination cut of $\delta\geq-37^\circ$, the list contains 836 stars observable from CMO\footnote{\url{https://github.com/CosmicHitchhiker/std_telluric_a0v}}. The stars are distributed fairly evenly over the sky, with fewer of them only near the pole. In practice, several standards at different airmasses can be found at any time. From this list we selected stars for the observations and modeling described below.

We determine the model spectrum of a standard directly from a high-quality $({\rm SNR}>300)$ observed spectrum, from which we have removed the main features of the response curve using a universal response curve derived from the spectrum of the white dwarf G191-B2B (we re-obtain the spectrum of this white dwarf whenever the channel wavelength ranges shift by $\gtrsim10$\AA). We fit the model to the continuum-normalized spectrum in the range $3900-5400${\AA}; we do not use the R channel, since it contains few strong stellar absorption lines but many telluric ones. We use the pySME package \citep{2023A&A...671A.171W} and fit only the general parameters of the stellar atmosphere:
$T_{\rm eff},$ $\log g,$ the factor [{Me/H}] that scales the solar metal abundances, and the microturbulent velocity $v_{\rm mic}.$

Because the instrumental resolution varies with wavelength and there may be systematic radial velocity shifts, we divide the spectrum into 5 segments and determine these parameters separately in each. Once the stellar parameters have been found, we compute the full spectrum over the TDS range in energy units and at high resolution. This spectrum must still be normalized by the unknown solid angle subtended by the stellar surface. We find this factor by matching the spectrum to the observed $V$ magnitude, using the standard (``generic'') filter curve from \url{https://svo2.cab.inta-csic.es/theory/fps/} and zero-magnitude fluxes tied to commonly accepted spectrophotometric standards (see Section~\ref{sect:phot}). After the flux normalization, the $B$ magnitude can be computed in the same way; we find that it never exceeds the observed $B$ magnitude. This discrepancy could of course be caused by inaccuracies in our model, but $B_{\rm syn}-B_{\rm obs}$ correlates with the depth of the interstellar lines in the spectrum, which indicates that the main cause is the neglect of interstellar extinction. We therefore use both observed magnitudes, $B$ and $V$, to set the flux scale, and determine both the normalization factor and the extinction $A_{V}$, assuming the standard extinction curve \citep{Cardelli-1989}. The resulting values of $A_V$ do not exceed 0.45, but standards with $A_V>0.3$ should be avoided or treated with special care: they show numerous interstellar lines, not all of which can be identified and removed during reduction.

The quality of the fit to the stellar absorption spectrum varies from star to star. How good a standard needs to be depends on the science goal; we characterize the quality of a model by the rms scatter in the region $4400-5500${\AA}, excluding the H$\beta$ line. We exclude it because, when two spectra of the same non-variable star are divided by each other, the ratio deviates noticeably from a constant at the cores of strong lines. These deviations cannot be fully removed by simple operations such as shifting the spectra or broadening them with a Gaussian, since they are caused by variable distortions of the instrumental profile when the slit is illuminated non-uniformly across its width.

\begin{figure*}
\centering
\includegraphics[width=\hsize]{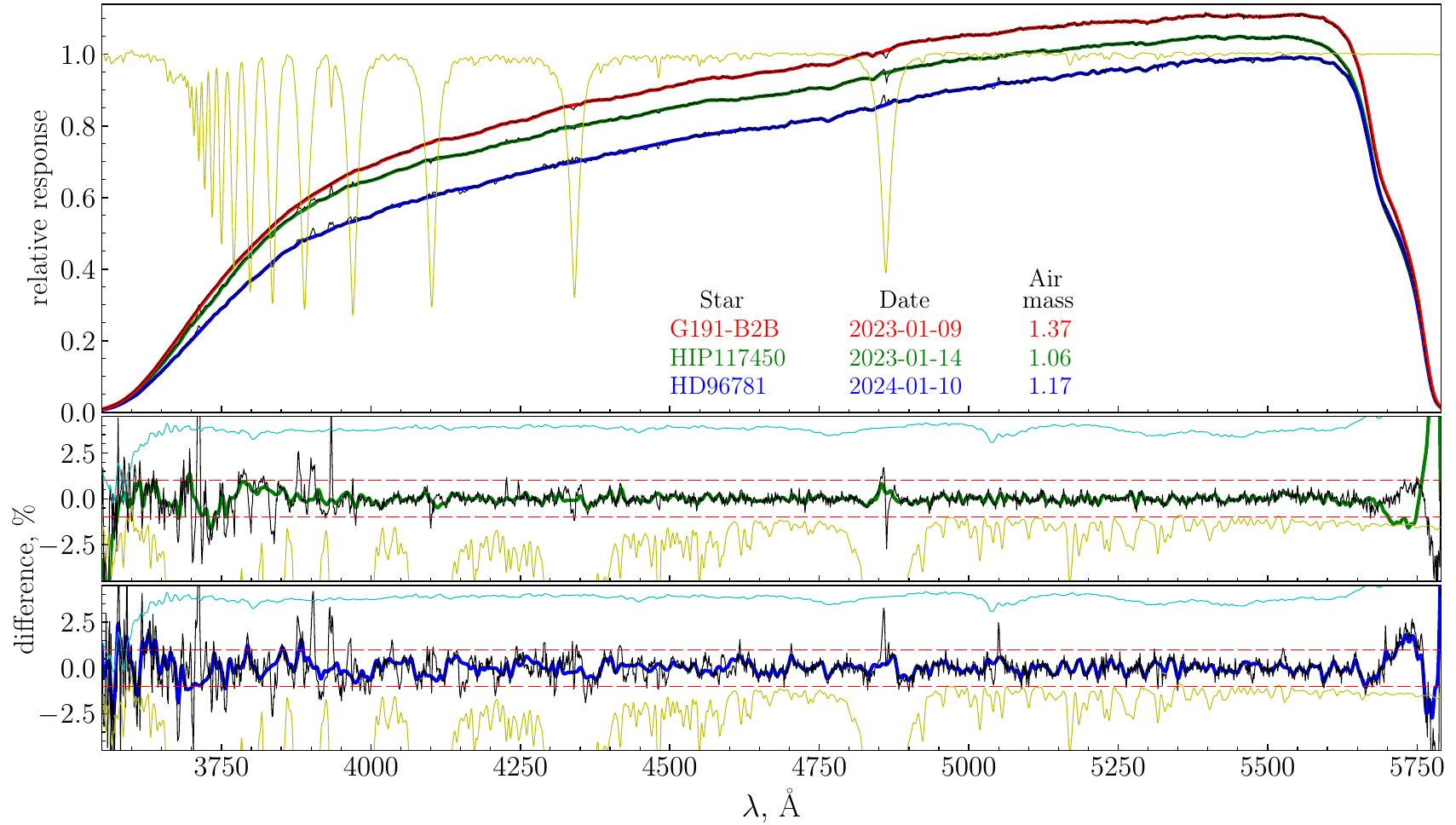}
      \caption{Shape of the B-channel response curves recovered from different standards. The curves are normalized to different values for ease of comparison. The upper curve is derived from the white dwarf G191-B2B, the middle one from the A0V star HIP117450, which has the best fit with a synthetic spectrum, and the lower one from the A0V star HD96781, which has the worst acceptable fit. The lower panels show the differences between these curves and the G191-B2B curve, after subtraction of the overall trend caused by differences in atmospheric continuum extinction. They show that the synthetic spectrum describes the observed lines to better than 1\% (red dashed lines), except for a small number of lines that can be removed manually. Thin black curves are the response curves before cleaning; colored curves are the final curves after cleaning and smoothing. For comparison, the thin yellow curve shows the normalized spectrum of an A0V star, and the thin light-blue curve shows the telluric lines; the latter was recovered from observations of the same star at different airmasses and scaled to an airmass of 1, with the overall trend subtracted and a vertical offset added for ease of comparison.}
         \label{fig:respB1asec}
\end{figure*}

\begin{figure*}
\centering
\includegraphics[width=\hsize]{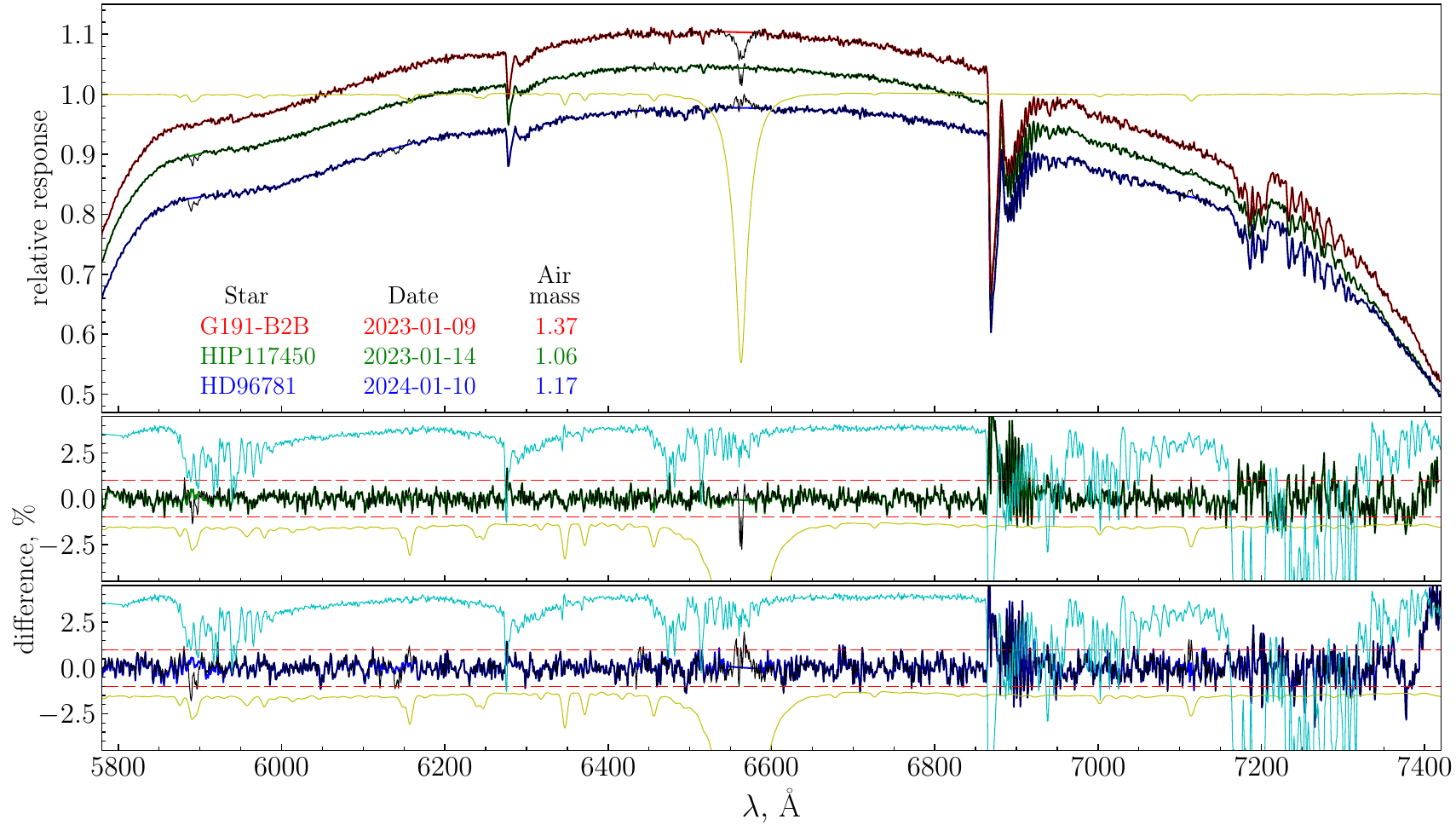}
      \caption{Same as Fig.~\ref{fig:respB1asec}, but for the R channel. Unlike in the B channel, the final curves are not smoothed.}
         \label{fig:respR1asec}
\end{figure*}

Table~\ref{tab:a0v} lists the stars we studied. We consider a model unsatisfactory if its scatter about the observations exceeds 0.4\%, and we do not use such standards any further. We observed 174 stars in total; 15 of them have poor models, and for 3 the quality of the model cannot be established because the SNR of the spectrum is too low (below 300). Two stars formally have $A_V<-0.1,$ which indicates poorly determined model parameters; the quality of the fit to their absorption spectra is also the lowest acceptable (a scatter of 0.3--0.4\%). The models of 37 stars are of the best quality, with a scatter of $\leq0.2$\%. Figs.~\ref{fig:respB1asec} and \ref{fig:respR1asec} show examples of response curves of different quality.
\begin{table*}
\renewcommand{\tabcolsep}{0.15cm}
\caption{Telluric standards}
\label{tab:a0v}
  \begin{tabular}{l|ccccc|cccc|ccccc}
\hline
Star & \multicolumn{5}{c|}{Model parameters} & \multicolumn{4}{c|}{Telluric correction} & \multicolumn{5}{c}{Spectrophotometry}  \\
     &$T_{\rm eff}$ & $\log g$ &[Me/H]& $v_{\rm mic}$&    Av   & $\sigma_{\rm obs}$ & $\sigma_{\rm m}$ & $N_{\rm obs}$  &$Q_{\rm t}$& $e_{V}$  &  $UR$ & $s_{V}$ &   $N_{\rm ph}$ &$Q_{\rm p}$\\
     &K             &         &      & {\kms} &   mag   & \%                 & \%               &                &           & \%       &  \%   & \%      &    & \\
\hline
BD+30\_3488   &  10733 & 4.50 & $ 0.38$ & 0.9 & $ 0.13$  &  0.18  &  0.26 &   4 & 2  &  $5.5$& $ -3.9$ &     &   1& N \\
\multicolumn{15}{c}{...}\\
HD96781      &   8894 & 3.94 &  0.14   & 3.0 & $-0.11$  &  0.27  &  0.39 &   3 & 3   &        &        &     &   0&   \\
\multicolumn{15}{c}{...}\\
HD192745     &   9888 & 4.10 & $ 0.19$ & 0.5 & $ 0.08$  &  0.12  &  0.21 &  18 & 2   &  $-0.2$& $ -0.6$ & 0.4 &   3& Y \\
HD193782     &   9811 & 4.25 & $ 0.22$ & 1.9 & $ 0.09$  &  0.22  &  0.30 &   3 & 3   &  $3.6$& $ -4.0$ &     &   1& N \\
HD194322     &   9791 & 4.40 & $ 0.27$ & 2.2 & $ 0.19$  &  0.39  &  0.48 &   1 & U   &        &        &     &   0&   \\
\multicolumn{15}{c}{...}\\
HIP41345     &  10688 & 4.25 & $ 0.55$ & 1.6 & $ 0.23$  &  0.35  &  0.42 &   1 & U   &        &        &     &   1& U \\
HIP41717     &   9602 & 4.24 & $ 0.16$ & 2.8 & $ 0.07$  &  0.25  &  0.34 &   1 & 3   &        &        &     &   0&   \\
HIP42606     &   9867 & 4.26 & $ 0.24$ & 0.5 & $ 0.04$  &  0.19  &  0.28 &   3 & 2   &  $-0.9$& $0.5$ &     &   1& Y \\
\multicolumn{15}{c}{...}\\
HIP66198     &  10203 & 4.22 &  0.15 & 1.6  & 0.02 &   0.11  &  0.17 &  49 & 1       &  $-0.5$ &$1.3$  & 0.2  &  2 &Y  \\
HIP67004     &   9913 & 4.17 &  0.32 & 3.3  & 0.23 &   0.24  &  0.47 &   3 & N       &        &        &      &  0 &  \\
HIP67139     &   9871 & 4.26 &  0.24 & 2.0  & 0.14 &   0.16  &  0.21 &   2 & 2       &        &        &      &  0 &  \\
HIP67599     &   9429 & 4.23 &$-0.03$& 2.5  & 0.12 &   0.18  &  0.26 &   1 & 2       & $-0.7$ &$1.8$  &      &  1 &Y  \\
HIP67848     &  10875 & 4.11 &  0.15 & 1.9  & 0.07 &   0.13  &  0.24 &  54 & 2       & $0.0$ & $-0.6$  & 0.0 &   2 &Y  \\
\multicolumn{15}{c}{...}\\
HIP117450    &   9983 & 4.18 & $-0.13$&  1.9 & $0.00$ &  0.12  &  0.16 &  28 & 1     & $0.4$ & $0.7$ & 0.8    & 3 & Y \\
\multicolumn{15}{c}{...}\\
\hline
\multicolumn{15}{p{0.9\textwidth}}{Only part of the table is shown; the full table\footnote{\url{http://deneb.sai.msu.ru/tds/A0V.txt}} contains 174 stars. $\sigma_{\rm obs}$ is the mean noise of the observations in the region $4400-5500${\AA}; $\sigma_{\rm m}$ is the root mean square deviation of the model from the observations in the same region after subtraction of the low-frequency component, and characterizes how well the model describes the spectral lines of the star; $N_{\rm obs}$ is the number of narrow-slit observations of the standard; $Q_{t}$ is the quality of the standard: 1 -- highest, 3 -- lowest acceptable, U -- undetermined because the observations are of insufficient quality, N -- unacceptable. Spectrophotometric quality: $e_V$ is the mean deviation of the standard from Bouguer's law at $\lambda=5500${\AA}, and characterizes the systematic error in the overall flux of the standard; $UR$ is the mean deviation of the spectral slope between 4000 and 6500{\AA}, and characterizes the quality of the color calibration with the standard; $s_V$ is the rms scatter of $e_V,$ and characterizes the variability of the standard and the reproducibility of the observations. $N_{\rm ph}$ is the number of the spectrophotometric observations, $O_{\rm p}$ -- is the quality for spectrophotometry (N -- unacceptable).}
 \end{tabular}
\end{table*}
\begin{figure}
\centering
\includegraphics[width=\hsize]{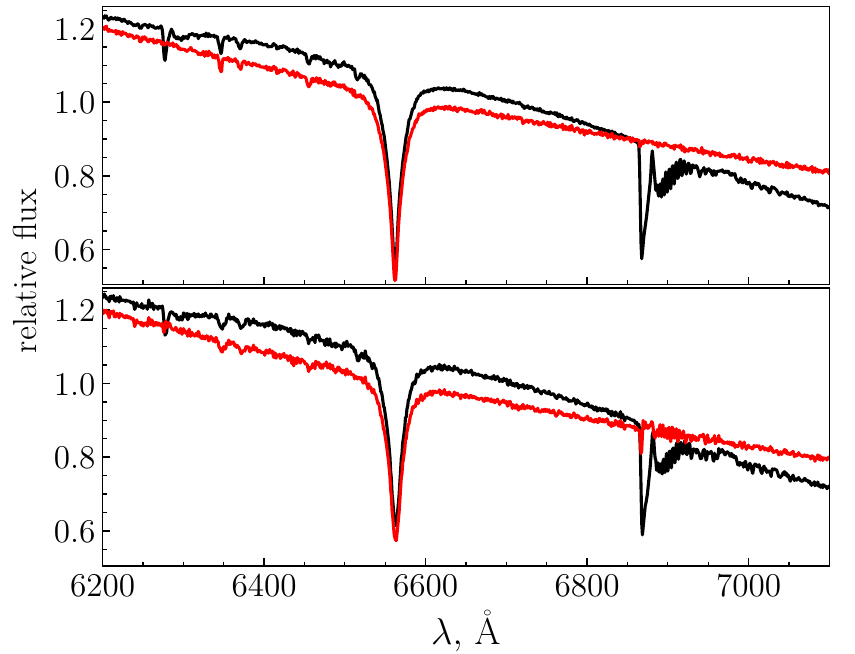}
      \caption{Telluric correction with A0V stars. Black curve: spectrum before correction for the response curve. Red curve: spectrum after correction, including the atmospheric transmission. The spectra are normalized to the same scale for ease of comparison. Upper panel: successful correction of the spectrum of HIP66198 ($alt=60^\circ$) with the standard HIP67848 ($alt=60^\circ$). Lower panel: example of an incomplete correction, caused by a difference between the instrumental profiles of the star HIP61534 ($alt=77^\circ$) and the standard HIP66198 ($alt=75^\circ$).}
         \label{fig:tc}
\end{figure}
Even the standards with the best models show local deviations of $\sim1\%$. We remove these manually when processing the response curve, replacing the deleted data with a linear fit to the edges of the gap. In the B and G channels we also smooth the response curve with a Gaussian of $\sigma=2$ pixels. This is acceptable because all the high-frequency sensitivity variations of the instrument have already been removed by the flat-field correction, and these channels contain no narrow telluric absorption lines. In the red channel, smoothing would broaden the telluric absorption lines, so we do not apply it.

Fig.\,\ref{fig:tc} shows the result of dividing the spectrum of a star by the response curve derived from another star. The telluric absorption lines can be removed completely, but this is not always achieved. The first reason is instrument deformations, which shift the wavelength scale. We usually correct for these shifts using sky emission lines (see Section~\ref{sect:wave}), but bright standards require short exposures ($\sim10$ s), in which the sky lines are too weak to be used for the wavelength correction. The wavelength scale could be corrected by taking an exposure of the calibration source, but it is much quicker to use the absorption band itself. The second reason, a major unsolved problem, is that the instrumental profile differs between the spectra of the object and the standard. The instrumental profile is determined not only by the instrument but also by how the object illuminates the slit across its width. In good seeing, the object and the standard may illuminate the slit differently: the mean width of the stellar image on the slit and the centering of the star both differ. The profiles then differ as well, producing zigzag artifacts at the positions of strong telluric absorption bands (see Fig.\,\ref{fig:tc}). Naturally, the wider the slit, the stronger this effect.

To correct a science spectrum for atmospheric transmission, we need spectra of standards taken at about the same time and at the same altitude as the object. This condition is not always met. If the altitudes differ, the absorption lines will be under- or overcorrected; the overall effect of the difference in atmospheric extinction is corrected for with the atmospheric transmission curve, which is presented in the next subsection.

At the red ends of all the channels, the throughput of the instrument is unstable in a way that cannot be calibrated out. The throughput at $\lambda>5600${\AA} in the B channel, $\lambda>5375${\AA} in the G channel and $\lambda>7260${\AA} in the R channel depends at least on the position of the object on the slit, both along and across it, on the focusing and possibly on some other factors, so the throughput at the ends of the channels drops by varying amounts. Although the size of the drop is not identical in all the channels, it is similar: a drop in throughput at the edge of the blue or green channel is accompanied by a roughly proportional drop at the edge of the red channel. The drop may differ between the object and the standard (e.g. because they are centered differently on the slit), which leads to a roughly linear decrease or increase of the flux in the calibrated spectrum, depending on which of the two had the higher throughput. In addition, the spatial profile changes sharply in this region, which can cause false cosmic-ray detections in optimal extraction. By default, therefore, this region is not used to build the model of the spatial profile, and cosmic-ray hits are not removed there. Formally, these parts of the spectrum could be flagged as poor quality and discarded altogether. For some tasks, however, the distortions are unimportant while the information in this part of the spectrum is critical: in redshift measurements, for example, important lines may fall in the region of the throughput drop-offs.

Another feature of the instrument looks similar to the throughput drop-offs but has a different origin. The way light is split between the channels, i.e. the throughput at the red end of the blue channel and the blue end of the red channel, depends on the polarization of the light. When polarized objects are calibrated with an unpolarized standard, the spectrum rises at the edge of one channel and falls by the same amount at the edge of the other.

Since the main purpose of the standards based on stars with spectral types around A0V is to correct for telluric lines, we refer to them below as telluric standards.

\subsection{Photometric accuracy of the telluric standards}
\label{sect:phot}
Slit losses cause errors in the overall flux level and even distort the slope of the spectrum, so there is no point in requiring high photometric accuracy from telluric standards. If absolute extra-atmospheric fluxes are needed, a wide slit must be used, and the absolute spectra of the comparison stars must be known as accurately as possible. Verified standards from the sources given at the beginning of this section can be used for this purpose. Here we investigate whether the stars in Table~\ref{tab:a0v} can be used for spectrophotometry.

We checked all the standards in Table~\ref{tab:a0v} for photometric variability using continuous TESS photometry over a time span of $\sim30$ days. For most of the stars, the rms scatter is consistent with the expected random noise and does not exceed 0.2\%. A few stars show weak periodic variability with an amplitude below 0.5\%.

\begin{figure}
\centering
\includegraphics[width=\hsize]{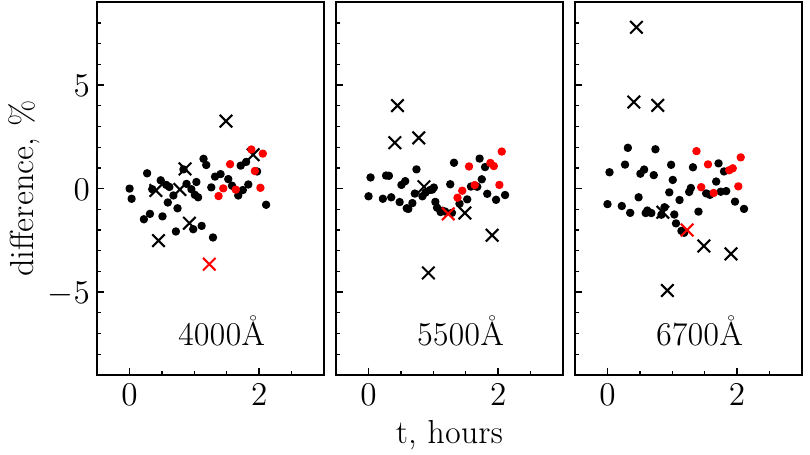}
      \caption{Deviations of the spectrophotometric standards (red markers) and telluric standards (black markers) from Bouguer's law on the night of 2025-03-24. Crosses mark standards that were not used in computing the parameters of Bouguer's law.}
         \label{fig:spstd}
\end{figure}

To determine the photometric accuracy of the telluric standard models, we observed as many spectrophotometric standards (P) and telluric standards (T) as possible with the wide slit in photometric conditions, over a wide range of airmasses. If the atmospheric conditions do not change, the response curve $r(\lambda)$ outside optically thick absorption bands should vary with airmass $m$ at each wavelength according to Bouguer's law:
\begin{equation}
\ln r(\lambda) = a(\lambda)m+b(\lambda), \label{eq:buger}
\end{equation}
where $a(\lambda)$ and $b(\lambda)$ are unknown coefficients that describe the spectral transmission of the atmosphere and the throughput of the spectrograph, respectively. Fig.\,\ref{fig:spstd} shows examples of the deviations of the P and T standards on one of the nights in three spectral regions, each 200{\AA} wide, centered on 4000{\AA}, 5500{\AA} and 6700{\AA}.

We initially found a small systematic discrepancy between the P and T standards in the blue region, including at the effective wavelength of the Johnson B filter. Since the model spectrum is tied to BV photometry, a discrepancy at 4400{\AA} and 5500{\AA} means that the zero-magnitude fluxes need to be refined. Using the data from all the nights, we adopted fluxes of $F_{\lambda}=6.384\times10^{-9}$ {\flunit} for the B filter and $F_{\lambda}=3.645\times10^{-9}$ {\flunit} for the V filter, with the ``generic'' transmission curves from \url{https://svo2.cab.inta-csic.es/theory/fps/}.

Although the observations were made in photometric conditions, on some nights the deviations reveal that the overall atmospheric transparency drifted with time; we did not use such nights. We checked the photometric stability in three ways: by monitoring the total extinction with the astroclimatic monitor\footnote{\url{https://obs.sai.msu.ru/cmo/astroclimatekgo/}} \citep{2016MNRAS.462.4464K}, by verifying that the counts in repeated spectra of the same star agree to within the noise ($<1$\%), and by verifying that the deviations of the response curves from Bouguer's law show no trends with time. Within our accuracy, the atmospheric transparency on a photometric night also shows no dependence on azimuth.

Among the P standards, Feige\,56 showed systematic deviations; \citet{2022ApJS..263....1R} also excluded it from their standards. On one night, the standard G191-B2B showed anomalous deviations of up to 7\%. This standard is well studied, however, and the deviations are probably observational errors, which can arise not only from clouds but also from poor centering of the star on the slit. For the T standards we adopted a rejection threshold of $\pm3$\%, which roughly corresponds to the full scatter of the P standards. A star was rejected if its deviation exceeded the threshold in at least one band (4000, 5500 or 6700{\AA}) on at least one night. Such stars are shown as crosses in Fig.\,\ref{fig:spstd} and make up about 20\% of the total.

Table~\ref{tab:std} gives the standard deviations for the remaining P and T standards; they are comparable, at $1-2$\% in the range $4000-7000${\AA}. The photometric accuracy at wavelengths $<4000${\AA} may be somewhat worse, because overlapping artifacts appear in the response curve where the Balmer lines crowd together. Even with a perfectly accurate model, the observed profile cannot be described exactly if the instrumental line profile is unknown, and for a wide slit this profile is set by the variable shape of the stellar image. The result is zigzag artifacts at the positions of deep lines. This effect is seen with both synthetic and observed spectra of the standards.

The spectrophotometric characteristics of the telluric standards we used are given in Table~\ref{tab:a0v}. In principle, all the stars can be used for spectrophotometry once their energy distributions have been tied to the spectrophotometric standards. However, we find that 80\% of our standards agree with the spectrophotometric standards to within the random scatter of $1-2$\% without any additional adjustment (see Table~\ref{tab:std}).

For spectrophotometric observations we recommend using 4--5 standards, which is enough to construct a good model of the system response and to estimate its accuracy. With T standards this does not take too much time: the spectrum of one standard takes 3 minutes on average, including pointing.

\begin{figure}
\centering
\includegraphics[width=\hsize]{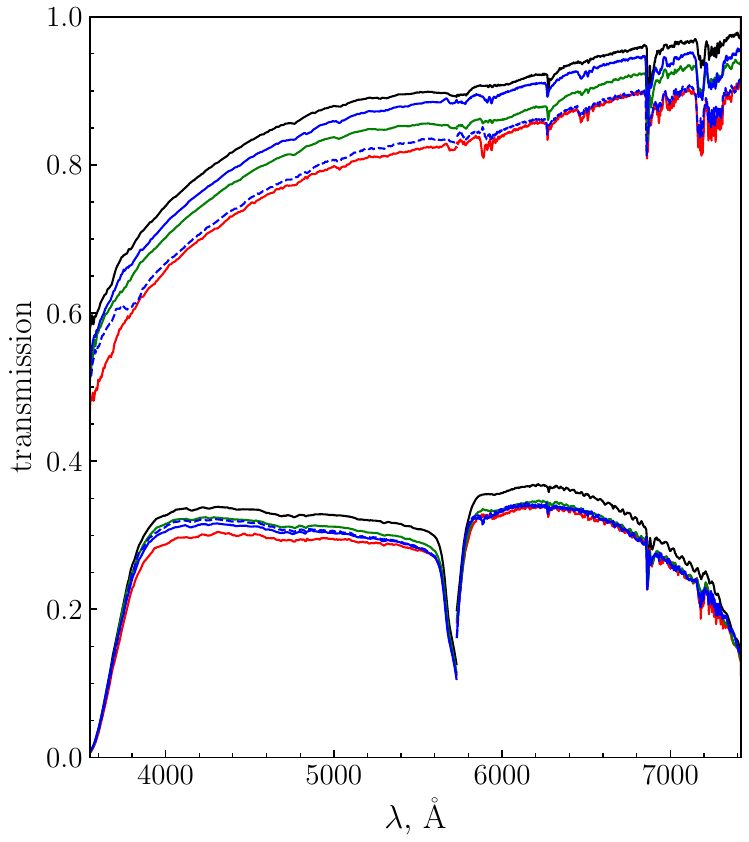}
      \caption{Transmission of the atmosphere at the zenith and throughput of the spectrograph on different nights:
      2023-12-20 (black line),
      2024-08-29 (red),
      2025-03-24 (green),
      2025-10-04 (blue) and
      2025-10-08 (blue dashed). Telluric lines are present in the response curve of the spectrograph because the unresolved profiles of strong telluric lines deviate from Bouguer's law (an analogue of the Forbes effect).}
         \label{fig:atm}
\end{figure}

By fitting Bouguer's law at each wavelength to many stars, we can compute the atmospheric transmission curve at the zenith, $e^{a(\lambda)}$, and the response curve of the telescope and spectrograph (from the coefficients $b(\lambda)$). Fig.\,\ref{fig:atm} shows these curves.

\begin{table*}
\renewcommand{\tabcolsep}{0.15cm}
\caption{Deviations from Bouguer's law.}
\label{tab:std}
 \begin{center}
  \begin{tabular}{l|cc|cccc|cccc|cccc}
\hline
         & & & \multicolumn{4}{c|}{$3900-4100$\AA} &   \multicolumn{4}{c|}{$5400-5600$\AA} &  \multicolumn{4}{c}{$6600-6800$\AA} \\
\hline
Date     & & & \multicolumn{2}{c}{P} &\multicolumn{2}{c|}{T}& \multicolumn{2}{c}{P} &\multicolumn{2}{c|}{T}& \multicolumn{2}{c}{P} &\multicolumn{2}{c}{T}  \\
yy\,mm\,dd   & $N_{P}$ &$N_{T}$  & $\overline{x},$ \%& $\sigma$, \%& $\overline{x},$ \%& $\sigma$, \%& $\overline{x},$ \%& $\sigma$, \%& $\overline{x},$ \%& $\sigma$, \%& $\overline{x},$ \%& $\sigma$, \%& $\overline{x},$ \%& $\sigma$, \%\\
\hline
22\,01\,17 &  1 &  3 & $ 0.22$ &$ -$ &$-0.07$ & $ 1.00$  & $-0.05$ &$ -$ &$ 0.02$ & $ 0.34$  & $-0.27$ &$ -$ &$ 0.10$ & $ 1.10$\\
23\,12\,20 &  4 & 41 & $-0.06$ &$ 1.04$ &$ 0.01$ & $ 0.90$  & $ 0.22$ &$ 0.73$ &$-0.02$ & $ 0.94$  & $-0.03$ &$ 1.00$ &$ 0.01$ & $ 1.40$\\
24\,08\,29 &  0 &  6 &         &        &$ 0.01$ & $ 1.52$  &         &        &$ 0.01$ & $ 0.83$  &         &        &$ 0.00$ & $ 0.92$\\
25\,03\,24 &  8 & 38 & $ 0.66$ &$ 0.81$ &$-0.13$ & $ 0.96$  & $ 0.62$ &$ 0.73$ &$-0.13$ & $ 0.70$  & $ 0.79$ &$ 0.68$ &$-0.16$ & $ 1.05$\\
25\,03\,29 &  0 & 10 &         &        &$ 0.00$ & $ 1.00$  &         &        &$ 0.00$ & $ 0.59$  &         &        &$ 0.01$ & $ 1.21$\\
25\,10\,04 &  5 & 21 & $ 0.13$ &$ 1.36$ &$-0.03$ & $ 0.92$  & $-0.04$ &$ 1.02$ &$ 0.02$ & $ 0.86$  & $-0.49$ &$ 1.48$ &$ 0.13$ & $ 1.40$\\
25\,10\,08 &  5 & 18 & $-0.40$ &$ 1.00$ &$ 0.12$ & $ 1.45$  & $-0.39$ &$ 0.85$ &$ 0.12$ & $ 1.44$  & $-0.70$ &$ 1.08$ &$ 0.21$ & $ 1.70$\\
\hline
 \end{tabular}
  \end{center}
\end{table*}

\section{Averaging spectra}
Observers usually take a series of exposures, which can then be averaged. This is an optional step in the standard reduction. We scale the spectra to the highest flux level and compute the weighted-mean spectrum:
\begin{equation}
\begin{split}
F(\lambda) &= \frac{\sum{C_kF_k(\lambda)W_k(\lambda)}}{\sum{W_k(\lambda)}},\\
W_k &= (C_k\sigma_k)^{-2},
\end{split}
\end{equation}
where the coefficients $C_k$ bring all the spectra to the same level. The flux level can vary between exposures because of clouds or variable slit losses. Since these effects can only reduce the observed flux, we scale all the spectra to the one with the highest flux, i.e. the one least affected by them.

\section{Considerations for different spectroscopic tasks}
In this section we summarize what we have learned from analyzing TDS observations of point sources, treating the TDS as a typical low-resolution instrument, and give practical recommendations for planning observations and obtaining more reliable results.

\subsection{Observing faint objects}
\begin{figure}
\centering
\includegraphics[width=\hsize]{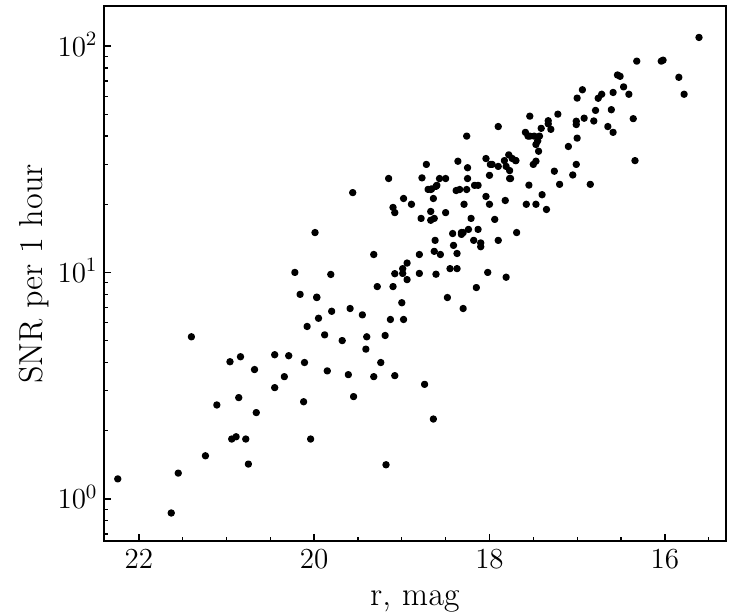}
      \caption{Signal-to-noise ratio per resolution element for objects from the SRG ground-based follow-up program, observed in $2020-2025$. The SNR is scaled to an exposure time of 1 hour, assuming that it varies as the square root of the exposure time. The $x$ axis gives $r$-band magnitudes from the Pan-STARRS survey; because the objects are variable, these may differ from the magnitudes at the time of observation.}
         \label{fig:tdssnr}
\end{figure}

Objects too faint to be seen in the TDS slit-viewing camera (fainter than $18^m-19^m$) are best not observed with the $1\arcsec$ slit. Pointing by coordinates is good enough to place an object in the $1\farcs5$ slit, but may not be accurate enough for the $1\arcsec$ slit, in which case light is lost. For extremely faint objects, whose spectra are not visible in single frames ($>20^m$), we average the frames before reducing them; in all other cases it is better to average the one-dimensional spectra. The objects we have observed have magnitudes brighter than 22. Fig.\,\ref{fig:tdssnr} can be used to estimate the signal-to-noise ratio (SNR) expected for an object of a given magnitude. It shows the measured SNR (the median over the spectrum) for $\sim200$ objects observed in various conditions from 2020 to 2025 as part of follow-up programs for objects discovered by the Spectrum-Roentgen-Gamma (SRG) orbital observatory
\citep{2020AstL...46..429D,2021MNRAS.508.3820S,2021AstL...47..661D,2022AstL...48..767K,2023AstBu..78..283B,2023AstL...49..599Z,2024AstL...50..744K}.

\subsection{Observing bright objects}
Objects that reach high signal levels ($10-50$ thousand counts per pixel) need a different observing approach. If such levels are reached in exposures shorter than a second, the data should be treated with caution. The actuation time of the shutter is $\sim0.05$~s, and although we correct for the variation of the exposure time across the frame (see Section~\ref{sect:nonlin_eff}), we have not tested whether the data are reproducible and correct for exposures shorter than 1~s. Bright objects are usually monitored to study the rapid variability of their spectral lines (e.g. \citep{2025ATsir1660....1K}). Such work requires a stable instrumental profile and should be done in poor seeing. Telluric absorption bands can be used to monitor the stability of the instrumental profile and the overall drift of the wavelength scale.

The SNR of bright objects is limited not only by the Poisson noise of the science spectrum but also by the precision of the flat field. If we average three flat-field frames with a typical signal level of $20000-30000$ ADU each, the flat-field error is smaller than the Poisson error of the object spectrum by a factor of about $1.5-2$, i.e. it contributes $10-20$\% to the total error. In relative measurements the contribution is smaller still if the same flat field is used for the whole series of spectra and the object does not move along the slit, since the same pixels are then used throughout. For example, if the seeing is $\sim 1\farcs5$ and the object spectrum shifts along the slit by $\lesssim 0\farcs5,$ the flat-field error contributes only $\lesssim4\%$ to the total error of relative measurements, which is negligible. However, these estimates do not include changes in the flat field itself between the science and flat-field exposures. Such changes arise from instrument deformations, which move the images of slit irregularities and, by shifting the wavelength scale, alter the fringe pattern. For bright objects, these changes can become the dominant source of distortion. We therefore recommend taking new flat-field frames every 15 minutes and, during the reduction, checking how they change and whether artifacts appear in the spectrum.

\subsection{Measuring radial velocities}
If a star is not centered accurately in the slit, its spectrum is shifted in wavelength, so radial velocities must be measured with a narrow slit. The larger the stellar image, the smaller this effect. Precise measurements should therefore be made with strongly blurred images, blurred either naturally by the atmosphere or artificially, by slightly defocusing the telescope \citep{2008AstBu..63...70M} or moving it back and forth perpendicular to the slit.

\begin{figure}
\centering
\includegraphics[width=0.75\hsize]{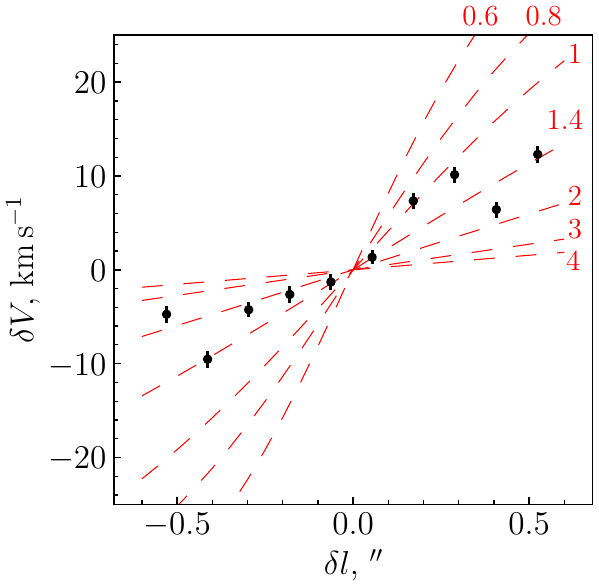}
      \caption{Radial velocity shift of a star in the R channel as a function of its position relative to the center of the $1\arcsec$ slit, $\delta l = l-l_0$. Black points: observations with ${\rm FWHM}=1\farcs3-1\farcs4.$ Red dashed lines: model curves from Eq.~\ref{eq:shiftVr} for the seeing ${\rm FWHM} = 0\farcs6 - 4\arcsec.$}
         \label{fig:shiftVr}
\end{figure}

We measured the radial velocity shift directly in the R channel by moving a star in azimuth by small offsets $\Delta Az$, which shift it within the slit by $l=\Delta Az \cos(Alt)$ (see Fig.~\ref{fig:shiftVr}). The seeing during the measurements was $1\farcs3-1\farcs4$, as estimated from the width of the spectrum. We determined the offset $l_0$ at which the star is centered in the slit from the peak of the flux as a function of $l$. A simple model reproduces the results well: the centroid shift of a Gaussian whose center is displaced by $\delta l$ from the center of the $1\arcsec$ slit:
\begin{equation}
\delta V(\delta l)=\frac{wc}{s\lambda_0}\frac{\int\limits_{-0.5}^{0.5}{g(x-\delta l, {\rm FWHM})}xdx}{\int\limits_{-0.5}^{0.5}{g(x-\delta l, {\rm FWHM})}dx}, \label{eq:shiftVr}
\end{equation}
where $g(x, {\rm FWHM})$ is a Gaussian profile; FWHM is the size of the stellar image; $w$ is the dispersion in {\AA}/pixel, with $w\approx1.2$ for the B channel, $w\approx0.56$ for the G channel and $w\approx0.88$ for the R channel; $s$ is the spatial scale, $\approx 0\farcs36/$pixel (see Eqs.~\ref{eq:scaleB} and \ref{eq:scaleR}); $\lambda_0$ is the wavelength at which the velocity is measured; and $c$ is the speed of light.
Real stellar images usually have extended wings, which illuminate the slit more uniformly and make the effect smaller than Eq.~\ref{eq:shiftVr} predicts (see \citep{2008AstBu..63...70M}).

\begin{figure}
\centering
\includegraphics[width=\hsize]{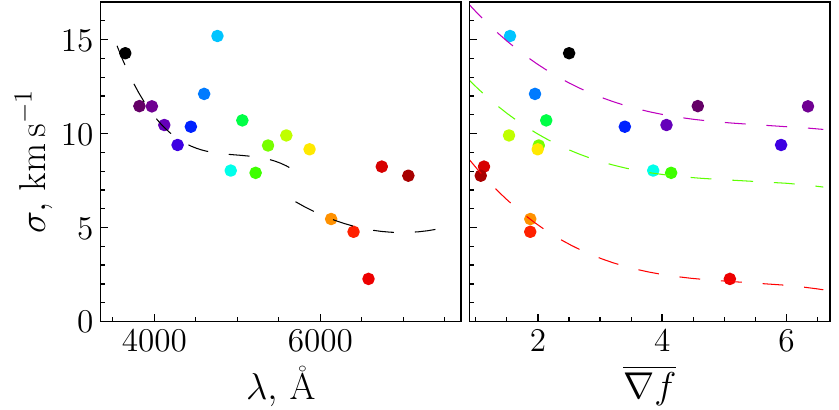}
      \caption{Precision of stellar radial velocity measurements with the $1\arcsec$ slit. On average, the precision varies with wavelength in the same way as the resolution and is approximately 1/25 of the FWHM in Fig.\,\ref{fig:resolution} (black dashed curves). The colored dashed curves highlight how the precision varies with the normalized gradient of the spectral features (Eq.~\ref{eq:grad}).}
         \label{fig:rv}
\end{figure}

However bright the object, exposures should be at least 5 minutes long, so that the sky lines used to correct the wavelength scale are recorded with sufficient signal. Fig.~\ref{fig:rv} shows the scatter of the radial velocity measurements for the star TYC 4416-1197-1 (V=12.3, spectral type G0V). We observed it on 15 nights in $2022-2025$ in poor seeing ($1\farcs7 - 4\farcs1$), with exposure times of $10-15$~min, and determined the change in radial velocity in wavelength intervals of $100-200${\AA} covering the whole working range of the spectrograph. The precision degrades towards shorter wavelengths. It is best (2.3\,{\kms}) for the H$\alpha$ line, thanks not only to the higher resolution and the many sky lines available for correcting the wavelength scale in the R channel, but also to the large depth of the line. Sharp spectral features obviously make radial velocity measurements more precise. To separate this effect from the degradation towards shorter wavelengths, the right panel of Fig.~\ref{fig:rv} shows the radial velocity scatter as a function of a quantity that characterizes the rms gradient of the spectrum, normalized by its error:
\begin{equation}
\overline{\nabla f} = \sqrt{\sum\limits_{i=1}^{N-1} \frac{(f_{i+1}-f_i)^2}{\sigma_{i+1}^2+\sigma_{i}^2}\frac{1}{N-1}}. \label{eq:grad}
\end{equation}

\section{Conclusions}
The observing and data reduction methods presented here are current at the time of writing, and we continue to improve them as new challenges arise in specific science projects. The instrument has now been well tested on objects from 4th to 22nd magnitude. The reduction steps we have described are implemented as a package of Python scripts, the current version of which is available at \url{http://deneb.sai.msu.ru/tds}.

Optimal extraction can be used to remove cosmic-ray hits from the spectra of both faint and bright stars, and also to improve the signal-to-noise ratio (SNR) for faint stars. For high-SNR spectra with sharp spectral features, the results of optimal extraction should be compared with those of linear extraction, because the fundamental difference between the point spread function and the spatial profile of the spectrum can produce reduction artifacts.

The response curve can be obtained more quickly by using stars with spectral types around A0V; the residual artifacts that the A0V star leaves in the curve are <1\%. With the $10\arcsec$ slit, spectrophotometry is possible to an accuracy of $\sim2$\%. With narrow slits, the error in the flux level is $<40$\% in most cases, and the spectral slope is distorted by up to 10\%.

Variability in the line profiles and equivalent widths of bright stars is best studied with the $1\arcsec$ slit in poor seeing, which keeps the line profiles stable. Because of instrument deformations, flat-field frames must be taken at least every $15-20$ minutes when bright objects are monitored.

When the size of the stellar image is ${\rm FWHM \gtrsim 2\arcsec}$, radial velocities can be measured with a precision of $\sim3$\,{\kms} in the R channel, degrading gradually to 15\,{\kms} in the B channel. However bright the object, exposures must be at least 5 minutes long if sky lines are to be used to correct the wavelength scale.


\acknowledgements
This study was conducted under the state assignment of M.V.~Lomonosov Moscow State University. The results were obtained using equipment purchased under the M.V.~Lomonosov Moscow State University Development Program.

\bibliography{tds}
\end{document}